\documentclass[
 preprint,
 superscriptaddress,
 amsmath,amssymb,
 aps,
]{revtex4-1}

\usepackage{graphicx}
\usepackage{dcolumn}
\usepackage{bm}
\usepackage{xcolor}
\usepackage{tabularray}

\begin{document}

\title{Effective Medium Theory for Concentrated Electrolytes based on Clusters of Short-Range Molecular Associations}

\author{Daniel M. Markiewitz}
\affiliation{Department of Chemical Engineering, Massachusetts Institute of Technology, Cambridge, Massachusetts  02139, USA}

\author{Dhyllan A. Skiba}
\affiliation{Department of Mechanical Engineering, Massachusetts Institute of Technology, Cambridge, Massachusetts  02139, USA}

\author{Betar M. Gallant}
\affiliation{Department of Mechanical Engineering, Massachusetts Institute of Technology, Cambridge, Massachusetts  02139, USA}

\author{Martin Z. Bazant}
\email{e-mail: bazant@mit.edu}
\affiliation{Department of Chemical Engineering, Massachusetts Institute of Technology, Cambridge, Massachusetts  02139, USA}
\affiliation{Department of Mathematics, Massachusetts Institute of Technology, Cambridge, Massachusetts 02139, USA}

\date{\today}

\begin{abstract}
Accounting for the distribution of local short-range structures, their “pure phase” physical properties, and structural inhomogeneities provide a general theory to capture the compositional variations in the effective macroscopic properties. We detail the foundations and restrictions of cluster effective medium (CEM) theory, a theory of macroscopic properties of concentrated electrolytes based on populations of clusters of short-range ion-ion and ion-solvent associations. Additionally, we formalize mean-field associating site thermodynamics (MFAST) theory connecting the populations' local molecular clusters to short-range ion-ion and ion-solvent associations. The bottom-up construction and simple formulation of the theories provide clear interpretations into macroscopic properties creating a MFAST-CEM framework. To validate and illustrate CEM's utility and robustness, we apply the MFAST-CEM framework parameterized by molecular dynamics simulations and experimental data to predict the dielectric permittivity, diffusivity, and cation transference number over a wide range of molalities available in the literature. Furthermore, the MFAST-CEM framework provides insights into how molecular-level interactions give rise to the macroscopic properties. Overall, our formulation allows for the quantitative prediction of the dielectric permittivity and diffusivity consistent with experiments that may be employed to understand and provide design rules for a myriad of electrolyte solutions.

\end{abstract}

\maketitle

\section{Introduction}
Molecular clusters are a ubiquitous feature of liquids. Within even a simple liquid, short-, medium-, and large- range order emerges and governs the solutions’ properties. Traditionally, focusing on molecular clusters in electrolytes has been reserved for higher order corrections or advanced theories~\cite{fuoss1957ionic,stillinger1968ion,avni2020charge,mceldrew2020theory}. However, recent studies have shown that these molecular clusters, governed by short-range associations, are critical in understanding battery electrolytes as well as concentrated electrolytes~\cite{borodin2017liquid,lim2018,yu2020asymmetric,mceldrew2021ion,McEldrewsalt2021,cheng2022emerging,efaw2023localized,yang2023all,hoane2024impact,lai2025linking,zhang2026water,stevenson2026evidence}. From effecting the composition of SEI formation to modulating the kinetics, molecular clusters are a clear frontier for enhancing energy storage devices~\cite{cheng2022emerging,hoane2024impact,lai2025linking,zhang2026water,stevenson2026evidence}. Additionally, these molecular clusters have been proposed to influence the bulk and electrical double layer structure~\cite{borodin2017liquid,lim2018,yu2020asymmetric,mceldrew2020theory,mceldrew2021ion,McEldrewsalt2021,efaw2023localized,yang2023all,goodwin2023theory,markiewitz2025ionic}.  

Justifiably, the role of short-range associations has seen increasing interest from the electrolyte community. These molecular-level interactions lead to short-range interactions that dominate in concentrated electrolytes compared to their weaker long-range Coulombic interactions that dominate in the dilute regimes. These effects are believed to underpin many useful properties such as transport and the electrochemical stability window in these concentrated electrolytes. Countless simulations have been able to understand these effects for individual cases; but, a robust understanding of these short-range interactions is limited~\cite{borodin2017liquid,yu2020asymmetric,mceldrew2021ion,McEldrewsalt2021,efaw2023localized,stevenson2026evidence}. Theory provides some qualitative insights as to how these associations affect molecular structuring and trends in their transport properties in the bulk~\cite{mceldrew2021correlated,mceldrew2021ion,McEldrewsalt2021,goodwin2023theory}. Extensions to these theories provide qualitative insight into the structuring near the electrical double layer and their interfacial properties such as the differential capacitance~\cite{goodwin2022gelation,markiewitz2024electric,markiewitz2025ionic,goodwin2025theory}. Introduction of “Cluster Effective Medium” (CEM) theory in Ref.~\cite{Experimental} with the formal development in the companion paper~\cite{Compan_PRL}, should provide better insight for a general theory of macroscopic properties from the short-range interactions that has remained underdeveloped.

The design and optimization of battery electrolytes is based on key bulk and interfacial properties as well as cost. In the bulk, these macroscopic properties are the diffusivity, ionic conductivity, viscosity, thermal conductivity, and dielectric permittivity. These properties are somewhat accessible for dilute electrolytes but predicting them in concentrated solutions has been less fruitful. The challenge comes from the rise in ionic associations as these associations change the microscopic physics governing these properties. This feature has been confirmed by experiments~\cite{borodin2017liquid,lim2018,efaw2023localized,stevenson2026evidence}, simulations~\cite{borodin2017liquid,yu2020asymmetric,mceldrew2021ion,McEldrewsalt2021,efaw2023localized,stevenson2026evidence}, and theoretical~\cite{mceldrew2021ion,McEldrewsalt2021} studies. In the case of the diffusivity, it has been shown that the free ions contribute significantly to ionic diffusivity and conductivity~\cite{feng2019free}; but, no simple theory quantitatively captures these effects. Meanwhile in composite solutions, there has been a rich history predicting these properties using approaches such as effective medium theory~\cite{wiener_abhandlungen_1912,bruggeman1935berechnung,hashin_variational_1962,hashin_variational_1962-1,torquato2002random}. These approaches are founded in the idea that the composite solution has different regions that modulate the macroscopic properties. Effective medium theories allow one to back out an effective macroscopic property, such as ionic diffusivity, by averaging over the effective regions and their structures. Leveraging effective medium theory with short-range molecular associations forms the backbone of our theory.

\begin{figure}[h!]
     \centering
     \includegraphics[width= .75\textwidth]{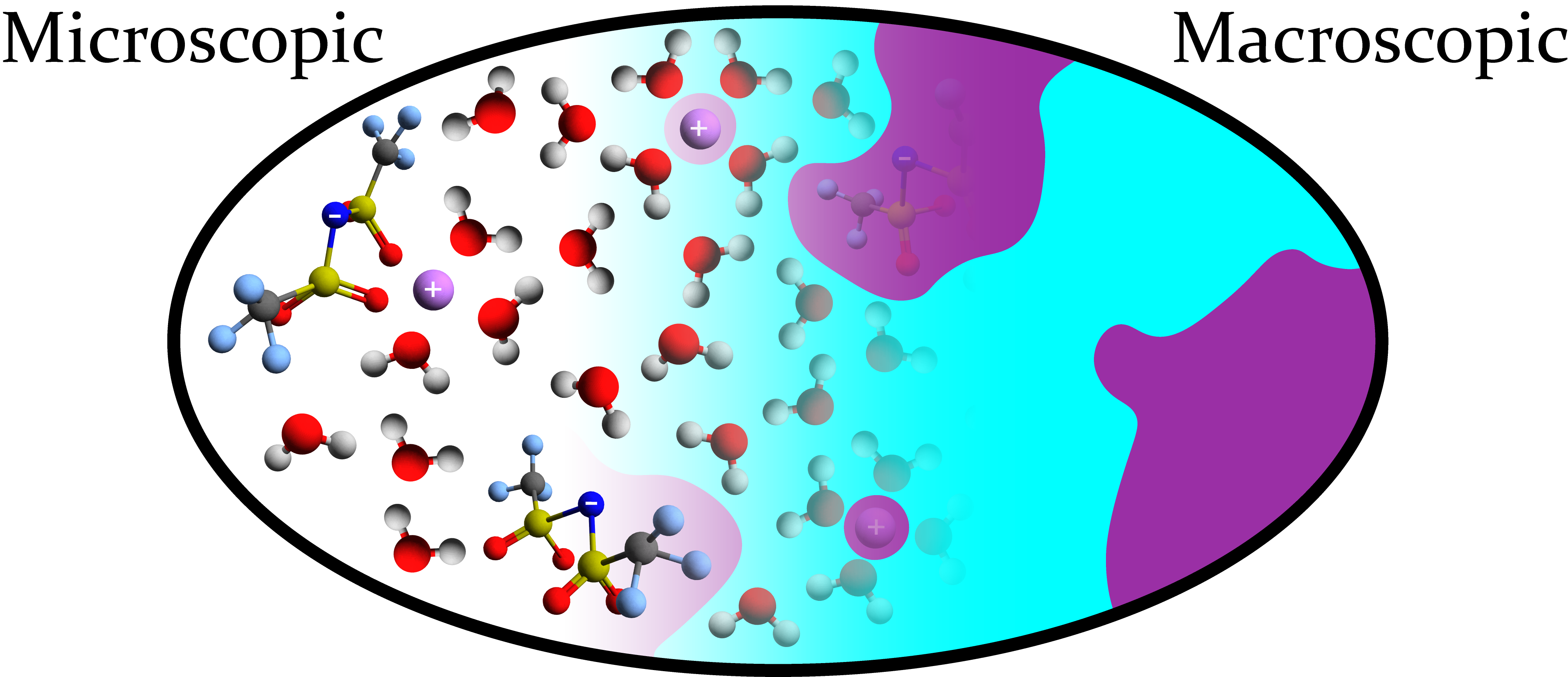}
     \caption{Schematic of microscopic molecular clusters giving rise to macroscopic properties by forming piecewise continuous domains with particular “pure phase” physical properties.}
     \label{fig:Schematic}
\end{figure}

In this article, we formalize the foundations and limitations of cluster effective medium (CEM) theory and mean-field associating site thermodynamics (MFAST) theory. CEM theory quantitatively captures the variations in the concentrated electrolyte's macroscopic properties using molecular domains that can be captured through short-range molecular associations with MFAST, generalized effective medium theory mixing rules, and experimental limiting values as depicted in Figure~\ref{fig:Schematic}. Focusing on the local structure enables our theory to be applied to a broader set of electrolytes than previous theories. To demonstrate CEM's utility, the MFAST-CEM framework with molecular dynamics simulations and experimental parameterization is employed to quantitatively predict the dielectric permittivity and diffusivity of common concentrated electrolytes. Additionally, the MFAST-CEM framework can provide fundamental insights into the macroscopic properties of these concentrated electrolytes.

\section{Theory}

The development of cluster effective medium theory (CEM) originates through application of both microscopic and macroscopic physics to capture macroscopic properties such as molecular diffusivity, electrical conductivity, thermal conductivity, and dielectric permittivity~\cite{Compan_PRL}. Microscopically, we posit that the local solvation environment of a species determines which pathways are accessible for its molecular contribution to the effective properties. To capture these distinct microscopic classifications, one needs a statistical theory of short-range associations. Macroscopically, we assert that the solution composition can lead to regimes of distinct properties that must be averaged to obtain the effective macroscopic properties for said region and solvation resolved species. Here, one can account for these effects with ideas from effective medium theory, which have long been used to predict effective properties~\cite{maxwell1873treatise,garnett1904xii,wiener_abhandlungen_1912,bruggeman1935berechnung,hashin_variational_1962,hashin_variational_1962-1,torquato2002random}. In short, one arrives at generalized mixing rules for concentrated electrolytes:
\begin{equation}
    \label{Unified}
    \sigma^{eff} = f\left(\{\phi_i\},\{\sigma_i\}\right)
\end{equation}

\noindent Here, $\sigma^{eff}$ is the effective macroscopic property, e.g. electrical conductivity, $\{\phi_i\}$ is the set of the domains' volume fractions, $\{\sigma_i\}$ is the corresponding set of properties in the domains, and $f\left(\{\phi_i\},\{\sigma_i\}\right)$ is the mixing rule used to average the domains properties. From our assertion that the local solvation environments governs species contribution to macroscopic properties, the domains can be classified by the molecular microstates:
\begin{equation}
    \label{g_phi}
    \phi_i = g\left(\{\varphi_j\},\{\theta_j\}\right)
\end{equation}

\noindent Here, $\{\varphi_j\}$ is the set of species volume fractions, $\{\theta_j\}$ is the set of molecular microstates present, and $g\left(\{\varphi_j\},\{\theta_j\}\right)$ maps the individual domains volume fractions. In some cases, this mapping can be as simple as $\phi_i = \varphi_i$ or more complex depending on the microstates. 

The microstates $\{\theta_j\}$ can be classified by local features such as the composition of the first solvation shell or by non-local structuring such as the clusters identity beyond the nearest neighbors. For example, a species being free means its first solvation shell contains only solvent. Additionally if there are only two ions of different charges in a cluster, it would be classified as a contact ion pair (CIP). In general, these likelihoods of microstates for a species $i$ can be written as $\mathcal{P}_i(k)$ where $k$ indexes the microstate. If we consider the microstate as the local coordination environment, the likelihoods can be written as $\mathcal{P}_i(\{n_j\})$ where $\{n_j\}$ enumerates each species associated to species $i$.

To utilize cluster effective medium theory, one needs the following: (1) a theory of how these “pure phase” physical property interact and can be averaged (Section~\ref{EMT}, Section~\ref{CEM-Pure}, \& Section~\ref{CEM-Collective}), (2) the equilibrium distribution of molecular clusters (Section~\ref{ST_SRA}), and (3) a quantification of the “pure phase” physical properties and how they depend on the solution. The quantification of “pure phase” physical properties such as the pure solvent dielectric permittivity can be obtained either through experiments or simulations. However, uniquely identifying the “pure phase” physical properties for domains beyond the simple regions, i.e. pure solvent, becomes challenging without additional evaluations or a microscopic mechanistic theory of the dynamic response (Section~\ref{Comp}). Moreover, these intrinsic properties could depend on the cluster's local environment supporting the need to develop a self-consistent theory (Section~\ref{Disc}). Fundamentally, CEM theory can be thought of as governing the compositional variation in properties from the molecular heterogeneity. Achieving quantitative property predictions requires these characteristic properties that set the magnitude of the variations to be parameterized from experimental measurements, which can be done directly from experimental data as seen here or by fitting. 

\subsection{Effective Medium Theory}~\label{EMT}
Understanding the effective properties of a composite given its constituents has been a valuable and well-studied problem. A well-established class of approaches to this problem is known as effective medium theories. These theories account for the shape, orientation, and structure of inclusions in a composite to predict its effective properties and have been effective for understanding observed macroscopic properties in composites such as electrical conductivity, thermal conductivity, diffusivity, and dielectric permittivity. In this work, we focus on leveraging these theories for predicting the dielectric permittivity and molecular diffusivity in concentrated electrolytes. Moreover, the fundamental principles discussed here may be extended to other macroscopic properties such as electrical and thermal conductivity.

Fundamentally, effective medium theory states that given a composite with $n$ regions taking up some volume fraction $\phi_n$ each with its own distinct macroscopic properties $\sigma_n$, one can average over these regions and properties to get an effective property $\sigma^{eff}$ for the medium, i.e. Eqn.~\eqref{Unified}. Traditionally, $\sigma$ represents electrical conductivity and acts as a placeholder in these equations for similar macroscopic properties. Additionally, the volume fractions are typically macroscopic inclusion and not microscopic inclusions potentially classified by their local environments.

Historically, the first theory that laid the grounds for effective medium theory was published by Maxwell in 1875 where he calculated how the effective electrical conductivity would be affected by a dilute suspension of insulating or conducting spheres or cylinders~\cite{maxwell1873treatise}. In 1904, Maxwell Garnett published the first formal effective medium theory to account for how the relative dielectric permittivity was affected by inclusions~\cite{garnett1904xii}. Following this theory, countless additional effective medium theories for various properties, inclusion types, and structures have been developed~\cite{wiener_abhandlungen_1912,bruggeman1935berechnung,hashin_variational_1962,hashin_variational_1962-1,torquato2002random}. Moreover, macroscopic properties have been classified as distinct classes of effective medium theory problems~\cite{torquato2002random}. For completeness, we review the applicability and underlying physical basis for the common effective medium theory approaches of Bruggeman~\cite{bruggeman1935berechnung}, Hashin \& Shtrikman~\cite{hashin_variational_1962,hashin_variational_1962-1}, Wiener~\cite{wiener_abhandlungen_1912}, and Maxwell-Garnett~\cite{garnett1904xii}. For our investigation, we apply the most appropriate effective medium theories for these electrolytes and the macroscopic properties. For the explicit mathematical formulations of the common effective medium theory approaches and their application for the macroscopic properties of these concentrated electrolytes, see the SI~\cite{SI}.

Proper usage of the effective medium theory requires physical intuition of the systems, which is simplest to explain for a composite with two regions with distinct properties. For example, the Wiener effective medium theory is designed to predict upper and lower bounds for the effective properties of anisotropic composites~\cite{wiener_abhandlungen_1912}. These bounds act as the upper and lower values for the macroscopic properties of the composite. These bounds can also be visualized physically as the regions stacked parallel to the direction of flow for the upper bound and perpendicularly for the lower bound. Note that anisotropic or isotropic nature of a composite can depend on macroscopic property being considered. Similarly, the Hashin \& Shtrikman effective medium theory is designed to predict the upper and lower bounds for the effective properties of isotropic mediums~\cite{hashin_variational_1962,hashin_variational_1962-1}. Here, the upper bound can be visualized as hierarchical striped laminates with the most conductive phase surrounding the less conductive region. The lower bound can be visualized by core-shell particle packing, where the core is the more conductive phase. As these approaches capture the bounds, the measured property can transition from the lower to the upper bound and vice versa based on the variations in connectivity. The Bruggeman and Maxwell-Garnett effective medium theory can be used for either isotropic or anisotropic medium; but for the cases considered here, the basic isotropic models will be considered~\cite{bruggeman1935berechnung,garnett1904xii}. Additionally in these approaches, the models are constructed from a random distribution of inclusions instead of the bounded distribution of inclusions as employed in the previously theories discussed. In all these models excluding Wiener's approach, the various shapes of inclusions can be accounted for isotropically. In the main text, we treat the inclusions as spheres and discuss the non-spherical inclusions along with their treatment in the SI~\cite{SI}. This treatment means the Maxwell-Garnett case reduces to the Hashin \& Shtrikman upper bound. In our analysis, we consider only the effective medium theory approaches that align with the underlying physical environments in these electrolytes. Therefore, as concentrated electrolytes tend to be isotropic the Hashin \& Shtrikman upper bound and the Bruggeman approaches will be used. In the SI, we consider less-aligned effective medium theories and discuss their macroscopic predictions and why their behaviors are consistent with our theory's perspective~\cite{SI}.

\subsection{Mean-Field Associating Site Thermodynamics (MFAST) Theory}~\label{ST_SRA}
To employ CEM, one must obtain the equilibrium distributions of molecular clusters of the solution. This task can be done through various techniques theoretically~\cite{muller2001molecular,mceldrew2020theory}, computationally~\cite{seo2012electrolyte,mceldrew2021ion,efaw2023localized}, or experimentally~\cite{ebata1998vibrational,seo2012electrolyte,borodin2017liquid,efaw2023localized,lai2025linking}. Here, we highlight how to obtain the probability distribution of the microstates and the volume fractions from a statistical mechanical theory based on the pair-wise association free energies. This approach allows one to define the probability distribution of the microstates, $\{\theta_i\}$, and the species volume fractions, $\{\varphi_i\}$, needed to use cluster effective medium theory and creates the MFAST-CEM framework.

Short-range associations between oppositely charged ions and decorated with solvents leads to a rich set of microscopic environments. In concentrated electrolytes, this heterogeneity has been previously explored with mean-field cluster distribution theories to understand the thermodynamic bulk properties and behavior in the electrical double layer~\cite{mceldrew2020theory,mceldrew2021correlated,mceldrew2021ion,McEldrewsalt2021,goodwin2022gelation,goodwin2023theory,markiewitz2024electric,markiewitz2025ionic,goodwin2025theory}. Here, we seek to characterize the local solvation environment of the species. Therefore, the microstates will be defined as the local coordination environment and the likelihoods can be written as $\mathcal{P}_i(\{n_j\})$ where $\{n_j\}$ enumerates each species associated to species $i$. This simplification allows for a reduction in complexity and an increase in robustness for its application, which is discussed in generality in the Supplemental Information (SI)~\cite{SI}.

For simplicity, we examine an electrolyte with cations (+), anions (-), and solvent (s) where the solvent-solvent and solvent-anion associations are negligible, for the general cases see the SI~\cite{SI}. Now, consider each species $i$ to have some likelihood of being associated to another species $j$, which represents the association probability ($p_{ij}$). Furthermore, we can assert each species can form up to $f_i$ associations with other species and that these associations are site-independent. The functionality, $f_i$, can be determined by molecular dynamics (MD) simulation, chemical intuition, or existing experimental techniques. From the site-independence, the distribution of local solvation environments, $\mathcal{P}_i(\{n_j\})$, is a multinomial distribution for the cations and a binomial distribution for the anions and solvent:
\begin{equation}
    \label{PC_LMD}
    \mathcal{P}_{+}(n_-,n_s) = \frac{f_+!}{n_-!n_s!\left(f_+-n_--n_s\right)!}p_{+-}^{n_-}p_{+s}^{n_s}\left(1-p_{+-}-p_{+s}\right)^{f_+-n_--n_s}
\end{equation}
\begin{equation}
    \label{A_LMD}
    \mathcal{P}_{-}(n_+) = \frac{f_-!}{n_+!\left(f_--n_+\right)!}p_{-+}^{n_+}\left(1-p_{-+}\right)^{f_--n_+}
\end{equation}
\begin{equation}
    \label{S_LMD}
    \mathcal{P}_{s}(n_+) = \frac{f_s!}{n_+!\left(f_s-n_+\right)!}p_{s+}^{n_+}\left(1-p_{s+}\right)^{f_s-n_+}
\end{equation}

\noindent Overall from these likelihoods of a species $i$ to be in microstate $k$, $\mathcal{P}_{i}(k)$, one can calculate the concentrations of these microstates: $c_{i|k} = c_i\mathcal{P}_{i}(k)$. Thus, the concentration of bare species can be written as $c_{i|bare}=c_i\left(1-\sum_jp_{ij}\right)^{f_i}$. 

Generally, the microstates can also be defined based on non-local structures such as the ionic cluster that contains the species. For example, the likelihood of a cation being in a contact ion pair would be: $\mathcal{P}_{+}(CIP) = \mathcal{P}_+(n_-=1,n_s)\left(1-p_{-+}\right)^{f_--1}$. Generally one can enumerate through combinatorics these more specific microstate likelihoods, the challenge comes when there are cycles or structures that cannot be distinguished by knowing the number of species present in the cluster. This combinatorial treatment has been used widely and successfully in polymer physics and concentrated electrolytes~\cite{flory1953principles,stockmayer1943theory,stockmayer1952molecular,tanaka1989,tanaka1990thermodynamic,tanaka2002,mceldrew2020theory,mceldrew2021correlated,mceldrew2021ion,McEldrewsalt2021,goodwin2022gelation,goodwin2023theory,markiewitz2024electric,markiewitz2025ionic,goodwin2025theory}.

\begin{figure}[h!]
     \centering
     \includegraphics[width = 0.75\textwidth]{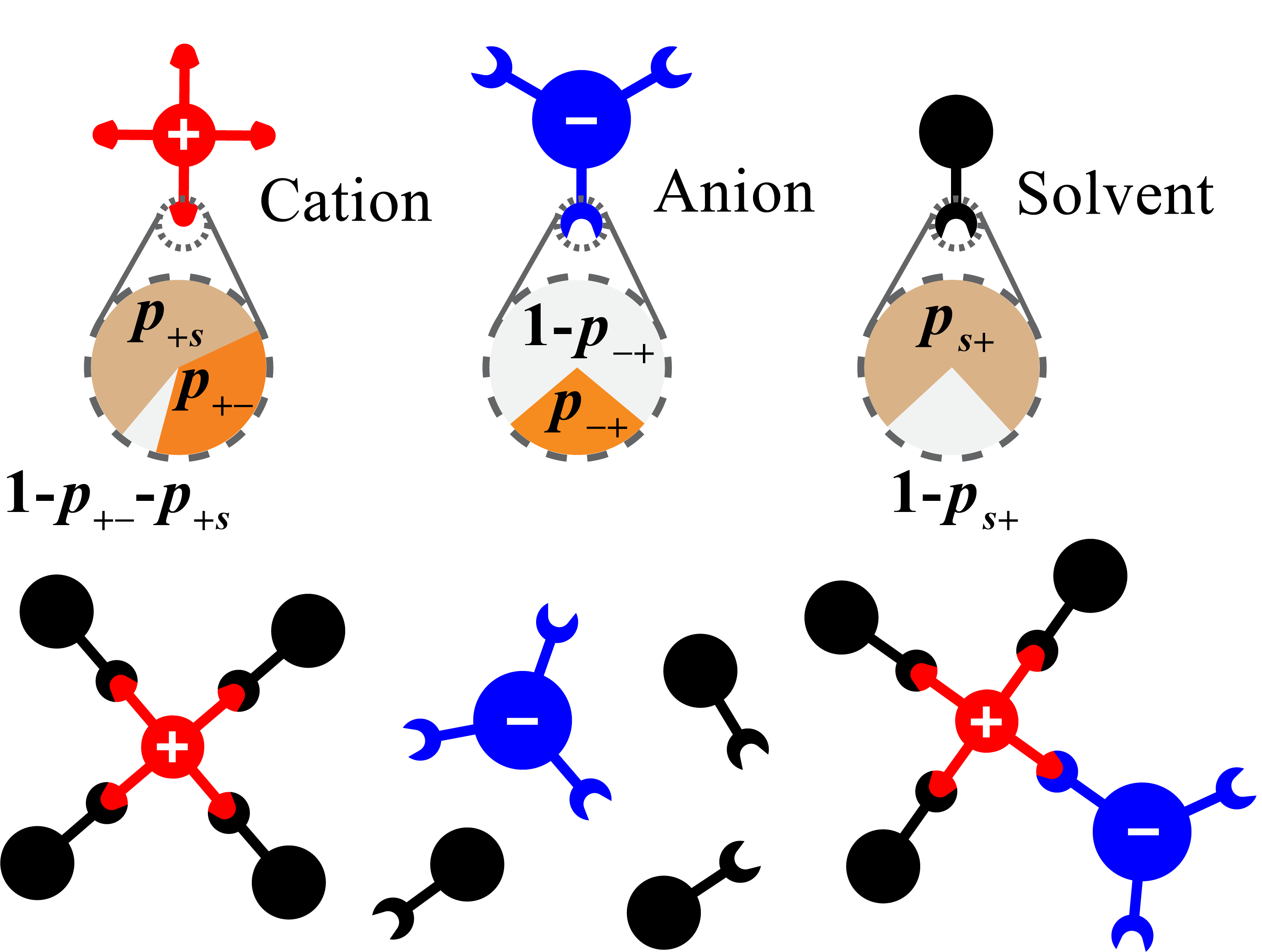}
     \caption{Mean-field associating site thermodynamics (MFAST) theory. Through accounting for the the likelihood of association between species sites, one can quantify the local solvation environment. These likelihoods are known as association probabilities, $p_{ij}$, and are governed by the Gibbs free energy of forming a short-range association, $\Delta g_{ij}$. Employing combinatorics allows for the predictions of the likelihoods of larger clusters.}
     \label{fig:ST-SRA}
\end{figure}

Now, let us construct the system of equations that governs the association probabilities. The number of associations present is a conserved quantity that provides a set of conservation equations. For the cation-anion associations,
\begin{equation}
    \label{CA_CoA}
    f_+c_+p_{+-} = f_-c_-p_{-+} = c_{+-}
\end{equation}

\noindent and for the cation-solvent,
\begin{equation}
    \label{CS_CoA}
    f_+c_+p_{+s} = f_sc_sp_{s+} = c_{+s}
\end{equation}

\noindent Here, $c_{ij}$ is the concentration of $ij$ associations. Building on this perspective of sites and associations, one can construct a set of mass action laws around the associated and unassociated sites. For cation-anion associations,
\begin{equation}
    \label{CA_MAL}
    K_{+-} = \exp\left(-\frac{\Delta g_{+-}}{k_BT}\right)= \Gamma_{+-} \frac{c_{+-}}{c_{+\o}c_{-\o}}
\end{equation}

\noindent and for cation-solvent associations,
\begin{equation}
    \label{CS_MAL}
    K_{+s} = \exp\left(-\frac{\Delta g_{+s}}{k_BT}\right)= \Gamma_{+s} \frac{c_{+s}}{c_{+\o}c_{s\o}}
\end{equation}

\noindent Here, $K_{ij}$ is the equilibrium constant, $\Delta g_{ij}$ is the Gibbs free energy of forming a short-range association between species $ij$, $\Gamma_{ij}$ is the quotient of activity coefficients, and $c_{i\o}$ is the concentration of open sites of species $i$: $c_{i\o}=f_ic_i\left(1-\sum_kp_{ik}\right)$. This structure explicitly illustrates the thermodynamic influence of the short-range associations on the local solvation environment. In previous cluster theories, an equivalent to $\Gamma_{ij}$ was implicitly set as the inverse volume of one of the species ($v_i^{-1}$) for all $\Gamma_{ij}$, such as the solvent or cation volume~\cite{mceldrew2020theory,mceldrew2021ion,McEldrewsalt2021,goodwin2023theory,markiewitz2024electric,markiewitz2025ionic,goodwin2025theory}.

In this work, we assert that the quotient of activity coefficients is equal: $\Gamma_{+-}=\Gamma_{+s}$. Additionally for simplicity, we assert that the cations always have a full solvation shell: $p_{+-}+p_{+s}=1$. This approximation, commonly called the sticky cation approximation, has been shown to typically be a reasonable approximation~\cite{mceldrew2021ion}. The sticky cation approximation requires cations to have a full solvation shell; therefore, the equivalent classification is hydrated cations, i.e. $c_{+|free}=c_+\left(1-p_{+-}\right)^{f_+}$. Note that the free classification represents clusters with no ionic associations; thus, certain bare classifications can also be described as free. Here, we can define the likelihood of a microstate based on the number of ionic associations, $\mathcal{P}_{i}(n_\pm=k)$, and free would be $\mathcal{P}_{i}(0)$. The sticky cation approximation implies that for cations the likelihood of a microstate takes the form $\mathcal{P}_{+}(n_-=k,n_s=f_+-k)$. Additionally, the sticky cation approximation introduces a singularity in the mass action laws that can be removed by dividing Eqn.~\eqref{CA_MAL} by Eqn.~\eqref{CS_MAL}, resulting in,
\begin{equation}
    \label{S_MAL}
    K_+=\frac{K_{+-}}{K_{+s}} = \frac{p_{-+}\left(1-p_{s+}\right)}{p_{s+}\left(1-p_{-+}\right)}.
\end{equation}

Through solving Eqns.~\eqref{CA_CoA}-\eqref{CS_CoA} with Eqn.~\eqref{S_MAL}, $\Gamma_{+-}=\Gamma_{+s}$, and $p_{+-}+p_{+s}=1$ one can obtain the association probabilities and in turn the various microstates at a given concentration given the Gibbs free energy of cation association, $\Delta g_+=\Delta g_{+-} - \Delta g_{+s} = -k_BT\ln{K_+}$.

\subsection{Cluster Effective Medium (CEM) Theory for Cluster “Pure Phase” Properties}~\label{CEM-Pure}
Classical continuum effective medium theory typically considers inclusions as simply the volume fraction of a continuum-scale additive that allows the theory to adequately predict macroscopic properties. However in these complex mixtures, the local solvation environments, i.e. clusters, can modify the properties in these regions. Therefore to consistently average over these heterogeneous solutions, both the volume fractions and the local solvation environments must be taken into account. Effectively, one can assume that each type of cluster occupies a given volume fraction with a particular “pure phase” physical property such as: dielectric permittivity, diffusivity, electrical conductivity, thermal conductivity, and magnetic permeability. This property is any that can be a coefficient in a “gradient-driven flux law” from a “potential-like variable" that approximately satisfies Laplace’s equation in each cluster's domain and flux conservation at each interface between cluster domains. From this perspective and “pure phase” parameterization, one could adapt classical continuum effective medium theories and rigorous bounds to enable the calculation of conductivity-like properties~\cite{wiener_abhandlungen_1912,bruggeman1935berechnung,hashin_variational_1962,hashin_variational_1962-1,torquato2002random}, i.e. $f\left(\{\phi_i\},\{\sigma_i\}\right)$. As CEM theory uses clusters as a basis to capture macroscopic property variations, parameterizing the “pure phases” is critical for quantitative predictions. In this work, we preliminarily parameterize the domains using experimental measurements. An example of how a microscopic mechanistic picture can be incorporated will be demonstrated later for the dielectric permittivity.

Cluster “pure phase” properties can be considered as those directly calculated from applying CEM theory. For example the dielectric permittivity, electrical conductivity, thermal conductivity, and magnetic permeability as these reflect the total effect of the individual clusters' contribution towards the macroscopic property. However, molecular diffusivity is not one of these properties as the CEM predictions would provide the individual clusters' diffusivity and not the species' diffusivity.
 
{\it Dielectric Permittivity --}
Dielectric permittivity represents the ability of a material to polarize in response to an electric field. Typical dielectric permittivities for reference are as follows: a vacuum is $\epsilon_r=1$, ionic species such as room temperature ionic liquids or individual ions like Li$^+$ are $\epsilon_r\sim(5,15)$, polar solvents such as acetonitrile or water are around $\epsilon_r\sim(20,100)$, and non-polar solvents such as hexane $\epsilon_r\sim(2,10)$. Electric fields can be applied with a frequency dependence; meaning beyond static dielectric permittivity, there is a frequency-dependent dielectric permittivity ($\varepsilon(\omega)$). Furthermore, the dielectric permittivity can be a complex valued ($\varepsilon=\varepsilon'+i\varepsilon''$). Here, the real component represents the typically dielectric permittivity, and the ratio of the imaginary to real component ($\varepsilon''/\varepsilon'$) is the dielectric loss tangent ($\tan(\delta_e)$). The dielectric loss $\delta_e$ represents the medium's ability to dissipate electromagnetic energy. In this section, we derive the CEM theory for the static dielectric permittivity; however using this model, similar predictions for the frequency-dependent dielectric permittivity, complex dielectric permittivity, and the dielectric loss could be constructed. 

The polarizability of a solution can be viewed as coming from a variety of processes that interact with the electric field at district frequencies. For example, dipole relaxation accounts for how dipoles respond to the applied field. Even atoms respond to the electric field as a dipole can be induced by displacing the atom's electronic cloud. Collectively these responses to the applied electric field determine the solutions dielectric permittivity. Consider the concentrated electrolytes to be a mixture comprised of molecular domains that varies with concentration from neat solvent to pure salt. One can view the free solvent as behaving analogously to the neat solvent and approximate the free ions, ionic clusters, and bound solvent as being its own domain with a limiting value fixed by experiments. Using effective medium theory's perspective, we have two regions to coarse-grain: a highly polarizable free solvent region ($\phi_p$) with pure solvent dielectric permittivity ($\epsilon_r^\circ$) and a weakly polarizable hydrated ionic region ($\phi_{wp}$) with concentrated solution dielectric permittivity ($\epsilon_r^\bullet$). 

\begin{figure}[h!]
     \centering
     \includegraphics[width= .75\textwidth]{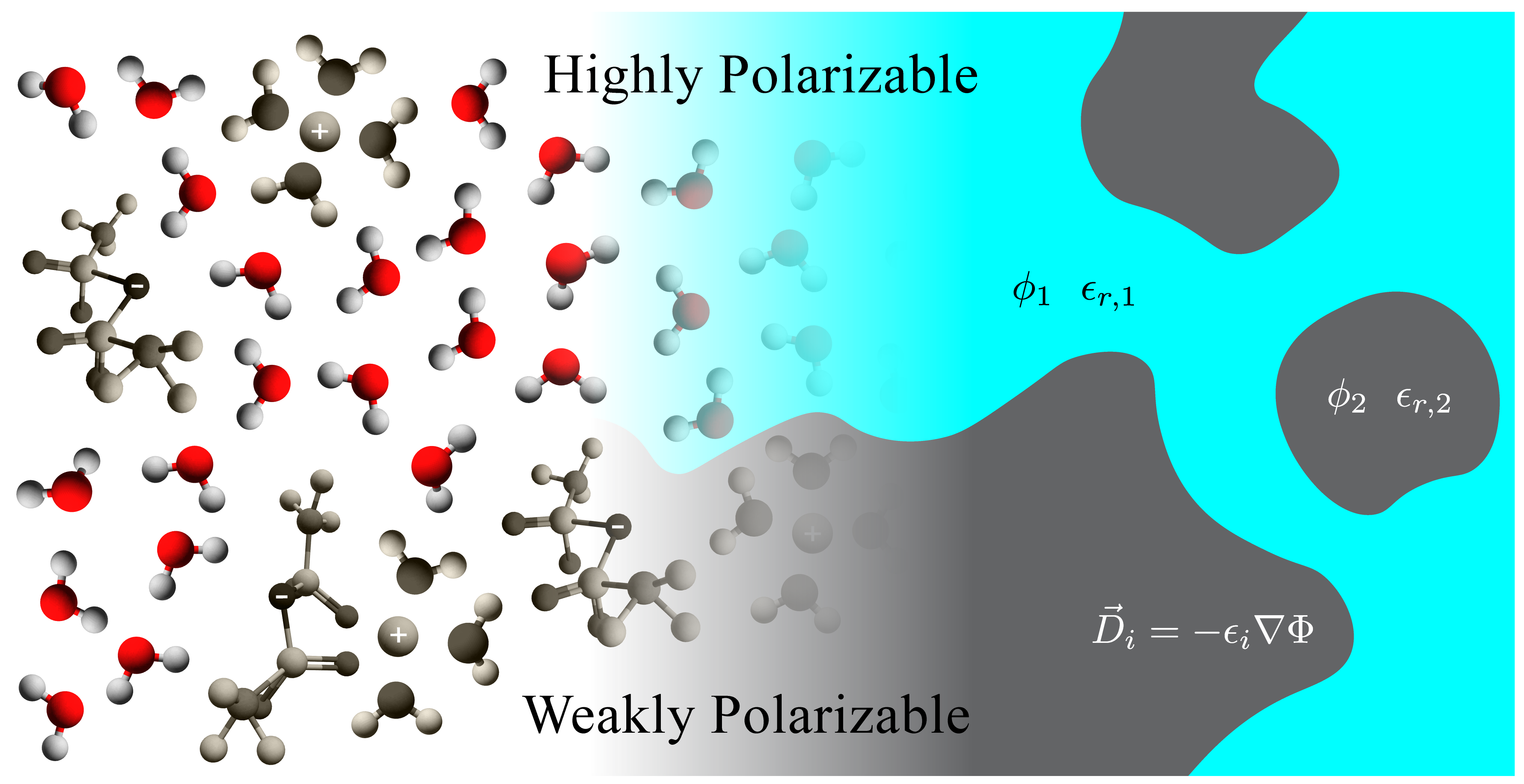}
     \caption{Cluster effective medium theory for dielectric permittivity. By identifying the microstates that a highly polarizable, free water molecules, and those that are weakly polarizable, ionic species and associated water molecules, one can coarse-grain these regions into domains with “pure phase” properties. Leveraging these microscopically inspired domains with effective medium theory one can predict the effective dielectric permittivity of the heterogeneous concentrated electrolyte.}
     \label{fig:DIE_Scheme}
\end{figure}

These concentrated electrolytes are generally isotropic and have shown structuring consistent with well-connected highly polarizable regions with dispersed weakly polarizable regions. From this perspective, one should expect the Hashin \& Shtrikman upper bound (H-S) and the Bruggeman (B) based approaches to perform well~\cite{hashin_variational_1962,hashin_variational_1962-1,bruggeman1935berechnung}. In this case, the CEM variants of the Hashin \& Shtrikman upper bound and Bruggeman approaches would be expressed as:
\begin{equation}
    \label{V_DE}
    \epsilon_r^{eff} = \begin{cases} 
      \left(\frac{\phi_{s|free}}{3\epsilon_r^\circ}+\frac{1-\phi_{s|free}}{2\epsilon_r^\circ+\epsilon_r^\bullet}\right)^{-1}-2\epsilon_r^\circ&, \text{ H-S} \\
      \epsilon_r^\bullet+\left(\epsilon_r^\circ-\epsilon_r^\bullet\right)\left(\frac{\epsilon_r^{eff}}{\epsilon_r^\circ}\right)^{1/3}\phi_{s|free}&, \text{ B} \\
   \end{cases}
\end{equation}
\noindent where $\epsilon_r^{eff}$ is the predicted measurable dielectric permittivity, $\phi_{s|free} = \varphi_s\mathcal{P}_s(0)$ is the volume fraction of free solvent, and the inclusions have been considered spherical. The additional formulations for the other effective medium theory approaches, their predictions, and how to account for the variations from the shape of the inclusions are discussed in-depth in the SI~\cite{SI}.

Beyond the initial two domain approach, one can propose a higher resolution decomposition. As discussed earlier, the key contributions to the dielectric constant is from the response of the set of multipoles and the induced dipole from electron cloud displacement. From this perspective, three domains can be classified: first, the free solvent region ($\phi_p$) having a strong polarizability with pure dielectric permittivity ($\epsilon_r^\circ$); second, the associated solvent region ($\phi_{ap}$) having a moderate polarizability with dielectric permittivity ($\epsilon_r^{*}$); third, the ionic species region ($\phi_{ip}$) having some weak polarizability with dielectric permittivity ($\epsilon_r^\dagger$). In the ionic domain, we ignore the dielectric contributions coming from the dipole, quadrupole, etc. from ionic associations; however, these effects could also be lumped into the ionic species dielectric permittivity. In the associated solvent domain despite its association, the solvent still has a dipole moment and can partially respond to the electric field without breaking its association. Proposing such a microscopic mechanistic picture for the dynamic process of the polarization in response to the electric field is one way to further establish CEM's predictions in the microscopic physics.

In this three domain approach, the CEM theory that captures highly polarizable regions connected with dispersed weakly polarizable regions should perform well. For this case, we consider the three-component Hashin \& Shtrikman upper (H-S UB) and lower (H-S LB) bounds, expecting the upper bound to provide adequate predictions:
\begin{equation}
    \label{TV_DE}
    \epsilon_r^{eff} = \begin{cases} 
    \left(\frac{\phi_{s|free}}{\epsilon_r^\circ+2\epsilon_r^{\dagger}}+\frac{\phi_{s|assoc}}{\epsilon_r^*+2\epsilon_r^{\dagger}}+\frac{\phi_{ions}}{3\epsilon_r^{\dagger}}\right)^{-1}-2\epsilon_r^{\dagger}&, \text{ H-S LB} \\
    \left(\frac{\phi_{s|free}}{3\epsilon_r^\circ}+\frac{\phi_{s|assoc}}{2\epsilon_r^\circ+\epsilon_r^*}+\frac{\phi_{ions}}{2\epsilon_r^\circ+\epsilon_r^{\dagger}}\right)^{-1}-2\epsilon_r^\circ&, \text{ H-S UB} \\
   \end{cases}
\end{equation}
\noindent where $\phi_{s|free}$ is the volume fraction of free solvent, $\phi_{s|assoc} = \varphi_s\mathcal{P}_s(1)$ is the volume fraction of associated solvent, $\phi_{ions}=\varphi_++\varphi_-$ is the volume fraction of ions, and, similar to the previous cases, the inclusions are viewed as spherical.

Unfortunately in the higher resolution perspective, there are two unknowns needed to predict the dielectric permittivity's variations with concentration. In the two domain approach, the pure solvent dielectric is obtained by direct experimentation or from the literature and the limiting concentrated regimes dielectric could be measured experimentally by testing a highly concentrated state. From the concentrated measurement, it could be used directly as $\epsilon_r^\bullet$, or one could extract a specific one according to the particular mixing rule chosen by solving for the $\epsilon_r^{CEM,\bullet}$ with fitting. We select the former option to demonstrate the robustness of the methodology; but for higher accuracy predictions, the latter can be performed. 

Now in the three domain cases, one cannot just use a single super-concentrated state to parameterize the additional regions' dielectric permittivity. Therefore, fitting would be required to predict the dielectric permittivity in the general version of this three domain model. However leveraging a simplified model, one can propose a simplified perspective to alleviate parameter fitting in the three domain approach. Consider a dipole pointed at a cation; in this example, there is an equilibrium orientation that one can consider zero degrees. Now if one rotates the dipole away from its equilibrium position angle with respect to the field ($\theta$) when it is past ninety degrees from $\theta$, one could classify it as unassociated. This simple perspective highlights how the associated solvents' dipoles can contribute meaningfully to the dielectric permittivity. Here, it is critical to determine how polarizability is being hindered. To do this, we turn to classical electrostatics. Physically when an electric field ($\mathbf{E}$) is applied to a medium with a relative dielectric permittivity, ($\epsilon_r$), then one can define a dielectric polarization density ($\mathbf{P}$) to describe the material's response.
    \begin{equation}
        \label{P_Field}
        \mathbf{P} = \epsilon_0(\epsilon_r-1)\mathbf{E}
    \end{equation}

\noindent where $\epsilon_0$ is the electric permittivity of free space. Using a Langevin dipole approach for the dielectric polarization, one can define $\mathbf{P}$ as the concentration of dipole moments:
    \begin{equation}
        \label{P_p}
        \mathbf{P} = c_s\mathbf{p}
    \end{equation}

\noindent where $\mathbf{p}$ is the dipole moment of an individual solvent molecule and $p_s=\left|\mathbf{p}\right|$ is its magnitude. Therefore as we want to account for associations in the simplified model that are hindering the polarization comparing free and associated solvents, we can consider solving for $\mathbf{p}^{free}/\mathbf{p}^{assoc}$. However as the dipoles are randomly fluctuating, these quantities will be expected values averaged over their possible angles at thermal equilibrium, $\langle\mathbf{p}^{free}\rangle/\langle\mathbf{p}^{assoc}\rangle$. Here the angles should be distributed based on a Boltzmann distribution weighted by the dipole's potential energy in the electric field at said angle ($\omega$). 
    \begin{equation}
        \label{U_p}
        U(\omega) = -\mathbf{p}\cdot\mathbf{E} = -p_s|\mathbf{E}|\cos(\omega)
    \end{equation}
    
\noindent Thus, the Boltzmann average of the dipole moment is,
    \begin{equation}
        \label{avg_p}
        \langle\mathbf{p}\rangle = \frac{\int_\Omega p_s\cos(\omega)\exp\left(\beta U(\omega)\right)\sin(\omega)\,d\omega}{\int_\Omega \exp\left(\beta U(\omega)\right)\sin(\omega)\,d\omega}\frac{\mathbf{E}}{|\mathbf{E}|}.
    \end{equation}
    
\noindent Here $\Omega$ represents all allowable angles and $\beta$ is the inverse thermal energy (1/$k_BT$). For the free solvent, $\Omega\in[0,\pi]$ and for the associated solvent with equilibrium associated angle ($\theta$) $\Omega\in[\theta-\pi/2,\theta+\pi/2]$. For the free solvent, this expression reduces to the classical Langevin dipole solution,
    \begin{equation}
        \label{free_p}
        \langle\mathbf{p}^{free}\rangle =-p_s\frac{\mathbf{E}}{|\mathbf{E}|}\mathcal{L}(\beta p_s|\mathbf{E}|).
    \end{equation}

\noindent Here $\mathcal{L}(x)=\coth(x)-1/x$ is the Langevin function. We can also analytically solve this expression for the associated solvent,
    \begin{equation}
        \label{bound_p}
        \langle\mathbf{p}^{assoc}\rangle =-p_s\frac{\mathbf{E}}{|\mathbf{E}|}\left(\sin(\theta)\coth(\beta p_s|\mathbf{E}|)-\frac{1}{\beta p_s |\mathbf{E}|}\right).
    \end{equation}

\noindent The above integral does not give a closed expression when we take the expected value for a uniform distribution of $\theta\in\left[0,\pi\right]$. However as we are after the behavior as $\mathbf{E}\rightarrow0$, we can take the leading-order terms from the Taylor series as $\mathbf{E}\rightarrow0$ to compare against. For simplicity, we continue the derivation for this simplified model in one-dimension:
    \begin{equation}
        \label{Linear_free_p}
        \langle p^{free}\rangle =-p_s\mathcal{L}(\beta p_s|\text{E}|)= -\frac{p_s^2\beta|\text{E}|}{3}+\mathcal{O}(|\text{E}|^3).
    \end{equation}
    \begin{equation}
        \label{Linear_bound_p}
         \langle p^{assoc}\rangle =-p_s\left(\sin(\theta)\coth(\beta p_s|\text{E}|)-\frac{1}{\beta p_s |\text{E}|}\right) = -\frac{p_s^2\beta|\text{E}|}{3}\sin^2(\theta)+\mathcal{O}(|\text{E}|^3)
    \end{equation}
    
\noindent Now, calculating the expected value of Eqn.~\eqref{Linear_bound_p} a uniform distribution of $\theta\in\left[0,\pi\right]$:
    \begin{equation}
        \label{Avg_Linear_bound_p}
         \langle p^{assoc}\rangle \approx  -\frac{2p_s^2\beta|\text{E}|}{9}
    \end{equation}

\noindent Thus, we can evaluate $\langle p^{free}\rangle/\langle p^{assoc}\rangle$ as $|\text{E}|\rightarrow0$ as the leading-order \text{E} will cancel resulting in,
    \begin{equation}
        \label{p_ratio}
         \lim_{\text{E}\rightarrow0}\frac{\langle p^{free}\rangle}{\langle p^{assoc}\rangle} =  \frac{2}{3}
    \end{equation}

\noindent 
Since as we are considering the free and associated solvent domains as their own regions, the dielectric permittivity of the associated solvent domains can be considered to be two-thirds of that of the free solvent region.

Therefore when using the three domain formulation for the dielectric permittivity, one can reduce the unknowns and get an initial prediction of the dielectric properties from our theory. To do this with the dielectric permittivity of a free solvent, one could assert the associated solvent's dielectric permittivity is $\epsilon_r^*=2\epsilon_r^\circ/3$ to a naive approximation. This version of the model is called the modified Langevin approach from its usage of the Langevin dipole perspective. Unless otherwise specified, we employ the upper bound version. In order to parameterize the ionic domains' dielectric permittivity, one could use a single concentrated measurement to fit it for individual effective medium theory approaches. Alternatively, one could assert $\epsilon_r^{\dagger}\approx5$ as a reasonable choice for the initial investigation since ions have dielectric permittivity of $\epsilon_r\sim(3,10)$~\cite{Bazant2011}. Implementing this latter idea, we seek to account solely for the ions' electronic polarization. Of note, that room temperature ionic liquids tend to have a dielectric permittivity of $\epsilon_r\sim(10,15)$~\cite{weingaertner2014static}. This enhancement beyond the electronic polarization is likely due to ion pairing. Future investigation into uniquely determining the dielectric permittivities of these domains could prove informative for greater understanding and model refinement. 

\subsection{Cluster Effective Medium (CEM) Theory for Collective Microstate Properties}~\label{CEM-Collective}
Under CEM theory, molecular clusters can display properties dependent not only on their identity but also on the general environment. When both of these effects need to be taken into account, the property can be considered as a collective microstate property. For example with molecular diffusivity, the cluster could exhibit a characteristic diffusivity in a neat solvent environment; however when other clusters or solvents are present, the effective diffusivity will also be influenced by the structural inhomogeneities. From simulations, one could determine these ideal characteristic diffusivity. From advanced experimental methods, one could access the effective diffusivities of the clusters. Through weighting the clusters' effective diffusivities by the species' likelihood of being in said cluster, one could express the species' diffusivity from its clusters diffusivities:
\begin{equation}
    \label{D_eff}
    \mathcal{D}^{eff}_i = \langle\bar{D}_i \rangle = \sum_{j\in\{\theta_k\}} \bar{D}_{i|j}\mathcal{P}_i(j)
\end{equation}

\noindent where $\mathcal{D}^{eff}_i$ is the predicted measurable diffusivity, $\bar{D}_{i|j}=f_{i|j}\left(\{\phi_k\},\{D_{k}\}\right)$ is the effective diffusivity of species $i$ in its $j^{th}$ microstate, and $\mathcal{P}_i(j)$ is the likelihood of species $i$ to be in its $j^{th}$ microstate. 

CEM theory's perspective is equivalent to how species diffusivities are measured by diffusion-ordered spectroscopy. In these experiments, one tracks how species labeled through nuclear magnetic resonance diffuse. The measured quantity after processing represents the average motion across these tracked species. This picture is analogous to averaging the species' microstates effective diffusivities by the microstates' likelihoods. The likelihood of a species being in a cluster can be determined through the equilibrium distribution using experiment, simulation, or theory. 

Overall, properties that are specific to an individual cluster may be connected to species properties through careful analysis. This unique structure of species macroscopic properties coming from the weighted averaged of their microstate macroscopic properties defines a unique class of properties, i.e. collective microstate properties.

{\it Ionic Diffusivity --}
Ionic diffusivity quantifies the ability of ions to migrate through a solution. In concentrated solutions, due to ion pairing a broad distribution of molecular clusters will exist. Using CEM theory, a species diffusivity can be obtained by the weighted average of the various clusters' effective diffusivites and the likelihood of the the species being in said cluster. Fundamentally diffusion can occur through different modes such as vehicular motion (e.g. ballistic collisions) and structural motion (e.g. molecular jumping). When considering the effective diffusivity of a species in a cluster both modes of motion must be accounted for, i.e. $\bar{D}_{i|j}=\bar{D}_{i|j}^{veh}+\bar{D}_{i|j}^{struct}$. Here we propose two potential mechanisms governing the microstate diffusivities; however, other formulations could provide equivalent predictions.

As molecular clusters grow in size, their vehicular mobility should decrease. Similarly as a species has more short-range ionic associations, the vehicular mobility of the microstate should decrease. Therefore, one may expect free species (species without any ionic associations) to vehicularly diffusive faster than ion pairs or clusters. For the first proposed mechanism, one can focus on the free ions' contributions and naively neglect the vehicular contributions from ions with ionic associations. The structural ionic diffusivity can occur in various ways. Here we account for structural diffusion arising from the breaking of an ionic association, transport to a new location, and reformation of an ionic association. We refer to this process as hopping. For highly concentrated solutions, vehicular transport tends to be hindered suggesting that hopping and other forms of structural diffusivity could play an important role in transport. These molecular clusters are expected to break apart and reform in response to thermal fluctuations allowing for the clusters' structure to remain dynamic. Therefore even if the clusters have lower vehicular mobility, the ions with only one ionic associations could break from the cluster, diffuse, and form short-range associations at a different location. This leading-order contribution is consistent with naively treating the ionic clusters as immobile. The second proposed mechanism still asserts that the clusters will have negligible mobility, but one can consider the contact ion pairs contribution. Additionally for simplicity, one can neglect the contributions from the structural diffusivity. In short, the second mechanism accounts for only the vehicular motion from free species and contact ion pairs.

\begin{figure}[h!]
     \centering
     \includegraphics[width = 1 \textwidth]{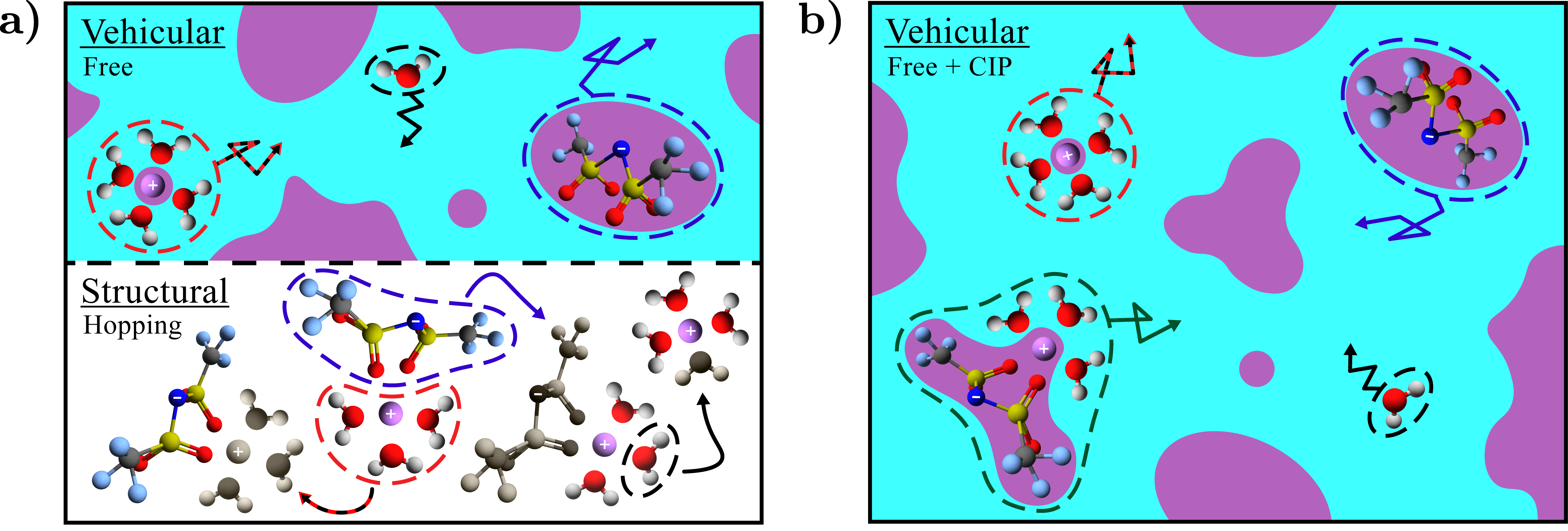}
     \caption{Proposed diffusion mechanisms using cluster effective medium theory. (a) Here the first potential mechanism is displayed, we consider only the free species to undergo meaningful vehicular diffusion, as depicted in the top section, and species that have only one ionic association can undergo structural diffusion, shown in the bottom section. The companion paper explores this potential mechanism~\cite{Compan_PRL}. (b) Depicts the second potential mechanism, where we consider only vehicular diffusion of free species and contact ion pairs (CIPs).}
     \label{fig:Diff_Scheme}
\end{figure}

Now, one can propose models for the individual diffusive contributions. Vehicular ion diffusion can be viewed as a random walk where collisions with other species can hinder molecular transport. From this perspective, ion-ion collisions should strongly impede their motion. In contrast, ion-solvent collision should not strongly impede their motion. Therefore from the perspective of ion diffusion in terms of effective medium theory, one can identify two regions: a mobile region ($\phi_m$) consisting of solvent and an immobile region ($\phi_{im}$) consisting of the volume the ions. The ionic diffusivity in the mobile phase can be viewed as the dilute diffusivity ($D^\circ$). The ionic diffusivity in the immobile phase is limited and considered as the hindered diffusivity ($D^\bullet$). Given that the immobile phase is comprised of ionic species, one can treat it in two main ways. First, one can consider the immobile phase as impermeable ($D^\bullet\approx0$), i.e. free ion diffusion through an immobile matrix. Second, one can consider the immobile phase as permeable, i.e. free ion diffusion through a heterogeneous matrix of high and low resistance.

Given that these concentrated electrolytes are generally isotropic and have shown structuring consistent with connected highly diffusive regions~\cite{borodin2017liquid}, one should expect the Hashin \& Shtrikman upper bound (H-S) and the Bruggeman (B) based approaches to perform well~\cite{hashin_variational_1962,hashin_variational_1962-1,bruggeman1935berechnung}. These perspectives are reflected in the schematic shown in Figure~\ref{fig:Schematic}. Mathematically, the impermeable Hashin \& Shtrikman upper bound and Bruggeman formulation can be expressed as:
\begin{equation}
    \label{V_Diff}
    \bar{D}_{i|j}^{veh} = \begin{cases} 
      D_{i|j}^\circ\frac{2\varphi_s}{3-\varphi_s} & , \text{ H-S} \\
      D_{i|j}^\circ \varphi_s^{3/2}& , \text{ B}
   \end{cases}
\end{equation}
\noindent and the permeable version as:
\begin{equation}
    \label{VP_Diff}
    \bar{D}_{i|j}^{veh} = \begin{cases}
    \left(\frac{\varphi_s}{3D_{i|j}^\circ}+\frac{1-\varphi_s}{2D_{i|j}^\circ+D_{i|j}^\bullet}\right)^{-1}-2D_{i|j}^\circ & , \text{ H-S Full} \\
    D_{i|j}^\bullet+\left(D_{i|j}^\circ-D_{i|j}^\bullet\right)\left(\frac{\bar{D}_{i|j}}{D_{i|j}^\circ}\right)^{1/d}\varphi_s & , \text{ B Full}
   \end{cases}
\end{equation}
\noindent where, $\bar{D}_{i|j}^{veh}$ is the effective vehicular diffusivity of the $i^{th}$ ion in its $j^{th}$ microstate, $\varphi_s$ is the volume fraction of solvent, and the inclusions have been considered spherical. In this work, the dilute diffusivity of free species, $D_{i|0}^\circ$, is set as the dilute diffusivity of the $i^{th}$ species, $D_{i}^\circ$. Additionally, the hindered diffusivity of free species, $D_{i|0}^\bullet$, is set as the super-concentrated diffusivity of the $i^{th}$ species, $D_{i}^\bullet$, as explored in the SI~\cite{SI}. For the second potential mechanism, the dilute contact ion pair diffusivity, $D_{i|CIP}^\circ$, is naively chosen to be the dilute diffusivity of the slowest ion in the contact ion pair. The variations caused by the shape of the inclusions and other effective medium theory formulations explored are defined in-depth in the SI~\cite{SI}.

The structural ionic diffusivity being accounted for in the first potential mechanism arises from the fluctuations of ionic clusters with the formation of short-range ionic associations after diffusing some distance. In highly concentrated electrolytes, ion pairing is significant. Naively as the concentration of ionic clusters grows, the contribution of structural diffusivity may increase. Even though clusters are expected to have a lower vehicular mobility compared to free species, the cluster's structure fluctuates allowing creating sub-clusters that can reform or associated with other clusters. To be consistent with ionic clusters being treated as immobile, one could consider species with only one ionic associations to be capable of hopping to new location after breaking their only ionic association. The likelihood of a species to only have one ionic association would be $\mathcal{P}_{i}(1)$. This hopping diffusivity ($D_i^{hop}$) can be viewed as a leading-order correction for structural diffusivity. For simplicity, $D_i^{hop}$ can be viewed as a constant; however, in reality, it can be influenced by the local environment and interactions.

Structural ionic diffusivity could be added to either version of the vehicular approaches; however, parameterizing the theory in a simple manner becomes challenging. The clearest way to parameterize $D_i^{hop}$ or $D_i^{\bullet}$ is to measure the diffusivity in the super-concentrated regime where the mobile diffusivity is effectively negligible. This approach is utilized in this work, while more refined methods for extracting these parameters are discussed in the SI~\cite{SI}. To uniquely parameterize both the hopping and hindered diffusivity, one would need to identify the individual vehicular and structural diffusivity contributions. This characterization may be possible with refined experimental techniques~\cite{charnay2025quantifying} and through molecular dynamic simulations~\cite{feng2019free}. However, this characterization increases the barrier to utilize this approach. Therefore, incorporating hopping or hindered transport individually is recommended. In this work, we consider the simple vehicular diffusivity with hopping. In the SI, the diffusivity predictions for simple vehicular diffusivity and hindered diffusivity are shown and discussed~\cite{SI}.

Following CEM theory, the various microstates' diffusivities must be weighted by the fraction of the diffusive species in the related microstate. For the first mechanism with vehicular motion of free ions and structural motion of ions with only one ionic association:
\begin{equation}
    \label{D_eff_m1}
    \mathcal{D}^{eff}_i = \bar{D}_{i|0}^{veh} \mathcal{P}_i(0) + \bar{D}_{i|1}^{struct} \mathcal{P}_i(1) 
\end{equation}

\noindent where $\mathcal{D}^{eff}_i$ is the predicted measurable diffusivity, $\bar{D}_{i|0}^{veh}$ is the effective vehicular diffusivity of the $i^{th}$ species without an ionic association, and $\bar{D}_{i|1}^{struct}$ is the effective structural diffusivity of the $i^{th}$ species with only one ionic association ($D_i^{hop}$). Here, $\mathcal{P}_i(k)$ can be calculated using the mean-field associating site thermodynamics (MFAST) theory with the sticky cation approximation, i.e. $\mathcal{P}_\pm(0)=\left(1-p_{\pm\mp}\right)^{f_\pm}$ and $\mathcal{P}_\pm(1) = f_\pm p_{\pm\mp}\left(1-p_{\pm\mp}\right)^{f_\pm-1}$.

For the second mechanism with vehicular motion of free ions and contact ion pairs:
\begin{equation}
    \label{D_eff_m2}
    \mathcal{D}^{eff}_i = \bar{D}_{i|0}^{veh} \mathcal{P}_i(0) + \bar{D}_{i|CIP}^{veh} \mathcal{P}_i(CIP) 
\end{equation}

\noindent where $\bar{D}_{i|CIP}^{veh}$ is the effective vehicular diffusivity of the $i^{th}$ species in a contact ion pair. Once again, $\mathcal{P}_i(k)$ can be calculated using MFAST with the sticky cation approximation, i.e. $\mathcal{P}_\pm(0)=\left(1-p_{\pm\mp}\right)^{f_\pm}$ and $\mathcal{P}_\pm(CIP) = f_+ p_{+-}\left(1-p_{+-}\right)^{f_+-1}\left(1-p_{-+}\right)^{f_--1}$.

From the perspective used for the ionic diffusivities, the CEM theory only needs the macroscopic volume fractions for the effective medium theory and applies the local solvation environment to account for the microstates available. Additionally in more complex mixtures, one could define other classifications of the microstates to account for the local solvation influences, e.g. diffusion in a mixed solvent electrolyte. These additions would increase the uncertainty in parameterization and require further studies to uniquely characterize their parameters.

Using the ionic diffusivity predictions, one could predict how the transference number varies with concentration. The cation transference number can be measured and calculated in various ways. Here, we define the cation transference number ($t_+$) based on the ionic diffusivities,
\begin{equation}
    \label{trans}
    t_+=\frac{\mathcal{D}^{eff}_+}{\mathcal{D}^{eff}_++\mathcal{D}^{eff}_-}
\end{equation}

{\it Solvent Diffusivity --}
Beyond ionic diffusivity, CEM theory can also predict the solvent diffusivity. Here, one must account for the vehicular motion of free solvent, associated solvent transport by cation motion, and its structural diffusion. Similar to the ionic diffusivity, hindered diffusive motion can be incorporated; however, classification of hindered and structural transport to the microstates requires a more refined protocols to identify their individual contributions. In short, the measurable diffusivity for solvents can be written as:
\begin{equation}
    \label{D_eff_solv}
    \mathcal{D}^{eff}_s = \bar{D}_{s|0} \mathcal{P}_s(0) + \bar{D}_{s|1} \mathcal{P}_s(1) 
\end{equation}

\noindent Here, $\bar{D}_{s|0}$ is the effective diffusivity of the unassociated solvent and $\bar{D}_{s|1}$ is the effective diffusivity of the associated solvent. Once again, $\mathcal{P}_i(k)$ can be calculated using MFAST, i.e. $\mathcal{P}_s(0)=1-p_{0+}$ and $\mathcal{P}_s(1)=p_{0+}$.

Similar to before, $\bar{D}_{s|0}$ can be calculated from effective medium theory; and as the regions of highly diffusive regions are connected, this structure suggests that the Hashin \& Shtrikman upper bound and Bruggeman approaches align with this physical perspective. Here, we use the simple vehicular approach with hopping and the simple vehicular approach with contact ion pair diffusion. Note, that other consistent approaches can be employed as discussed in the SI~\cite{SI}. Mathematically, the impermeable Hashin \& Shtrikman upper bound and Bruggeman formulation for $\bar{D}_{s|0}^{veh}$ can be expressed as in Eqn.~\eqref{V_Diff}.

Calculating $\bar{D}_{s|1}$ here is more sophisticated as the associated solvent can move through structural motion as well as be dragged along by cation transport if the coupled motion is strong. Effectively demonstrating a microstate that both vehicular and structural motion must be taken into account, $\bar{D}_{i|j}=\bar{D}_{i|j}^{veh}+\bar{D}_{i|j}^{struct}$. By accounting for both these ionic associated modes of transport, one arrives at:
\begin{equation}
    \label{D_beta}
    \bar{D}_{s|1}=\mathcal{D}^{eff}_++\bar{D}^{struct}_{s|1}
\end{equation}

\noindent where in the first mechanisms, $\bar{D}^{struct}_{s|1}=D^{hop}_s$ to account for the structural diffusion through solvent hopping, and in the second mechanism $D^{struct}_s=0$ as there is no structural motion incorporated in this mechanism.

Using CEM theory, coupled fluxes can, to some degree, be directly incorporated into the theory. In this case, some coupled fluxes can be captured in the diffusive motion of the associated solvent being dragged along from the cation motion. In other approaches, this effect is accounted for with coupled fluxes as the cation motion induces motion in the solvent, such as in models like Maxwell–Stefan diffusion. However in CEM theory, this effect sometimes can be directly incorporated.
    
\subsection{Cluster Effective Medium (CEM) Theory for General Macroscopic Properties}
The proposed cluster effective medium theory approach is expected to extend to other critical macroscopic properties such as the following: electrical conductivity, thermal conductivity, frequency-dependent dielectric permittivity, and complex dielectric permittivity in addition to connected macroscopic properties such as the cation transference number, thermal diffusivity, thermal effusivity, and dielectric loss to name a few. One must identify the key pathways, domains, and carriers for this approach to be successful. As highlighted for the dielectric permittivity and diffusivity predictions from CEM theory, the nature of the CEM prediction and how they reflect the microstates contributions can vary. CEM theory can apply the mean-field associating site thermodynamics (MFAST) theory to define the unique domains to average over and/or determining the weighting of microstate macroscopic properties that collective produce the species macroscopic property. In applying both CEM and MFAST theories, one arrives at the MFAST-CEM framework. Note, thermal and electrical conductivity are both classified as class A effective medium problems. Being in a similar class as the dielectric permittivity and diffusivity suggests that these macroscopic properties should also be predicted by CEM theory. Additionally, as these properties are similar to the dielectric permittivity they are expected to be cluster “pure phase” properties. The other classes of effective medium problems consider properties such as the fluid permeability that may also be accessible but additional testing would be required.

\section{Results}

Here, we apply our MFAST-CEM framework to quantitatively predict the dielectric permittivity and molecular diffusivities for model concentrated electrolytes Water-in-LiTFSI (lithium bis(trifluoromethanesulfonyl)imide) and Water-in-LiOTf (lithium triflouromethanesulfonate) over a wide range of molalities. For our analysis, we focus on the most applicable effective medium approaches for our predictions. In the companion paper, these predictions are highlighted for Water-in-LiTFSI~\cite{Compan_PRL}. We also highlight the current non-uniqueness of the proposed mechanisms in CEM theory, as a result of limited existing characterization of the characteristic microstate diffusivities. In the SI, we probe other effective medium theory approaches and discuss how their predictive capabilities align with the underlying perspective of CEM theory~\cite{SI}. Additionally, we apply the framework to qualitatively predict the profile for the Li$^+$ transference number. Leveraging CEM theory's perspective unlocks a simple mathematical basis to rationally design electrolytes. 

In all these cases, we benchmark our MFAST-CEM framework's predictions against experimental data from literature using parameters determined from experimental measurements at dilute and highly concentrated conditions~\cite{li2019transport,kim2021dynamic,asaki2002dielectric,horwitz2020mobility}. Given the wide range of experimental data used to test our framework, an in-depth discussion on the data extraction is included in the SI~\cite{SI}. Here we evaluate the framework against experimental data collected at 25$^\circ$C. Applying the MFAST-CEM framework for this work requires the Gibbs free energy of cation association ($\Delta g_+$). For our application, we extract $\Delta g_+$ from previous molecular dynamic simulations conducted by McEldrew \textit{et al.} at 26.85$^\circ$C~\cite{mceldrew2021ion}. This small variation in temperature should be negligible, and its effect on the association probabilities is discussed in the SI~\cite{SI}. Note that the Gibbs free energies do have a temperature dependence that should be explored in future studies. For these predictions, we calculate the volume fractions via a constant density approximation, using molality and species reference volumes, see SI for discussion and derivation~\cite{SI}. Overall to parameterize our framework, we turn to experimental and molecular dynamic simulation data shown in Table~\ref{tab:Param1} and Table~\ref{tab:Param2}. For how these parameters used for MFAST-CEM's predictions are obtained, see the SI~\cite{SI}.

\begin{table}
\caption{Ionic diffusivity parameterization for the mean-field associating site thermodynamics with cluster effective medium framework's predictions. These values were recorded at 25$^\circ$C except for the $\Delta g_{+}$ values, which were calculated from MD simulations at 26.85$^\circ$C.}
\label{tab:Param1}
\centering
\begin{tblr}{
  cell{1}{1-6} = {c},
  cell{2}{1-6} = {c},
  cell{2}{2} = {c=4}{},
  cell{3}{1-6} = {c},
  cell{4}{1-6} = {c},
  cell{5}{1-6} = {c},
  cell{3}{6} = {r=3}{},
  cell{6}{1-6} = {c},
  cell{6}{2} = {c=4}{},
  cell{7}{1-6} = {c},
  cell{8}{1-6} = {c},
  cell{9}{1-6} = {c},
  cell{7}{6} = {r=3}{},
  vline{2-8} = {1}{},
  vline{-} = {2-10}{},
  hline{1} = {2-7}{},
  hline{2-10} = {-}{},
}
    & $D_i^\circ$ (m$^2$/s) & $D_i^{hop}$  (m$^2$/s) & $v_i$ (\AA$^3$) & $f_i$~\cite{mceldrew2021ion} & $\Delta g_{+}$ (kJ/mol)~\cite{mceldrew2021ion}\\
\textbf{Water-in-LiTFSI} &  &  &  &  &  6.46 \\
Li$^+$ & 9.8$\times10^{-10}$~\cite{li2019transport}  & 5.5$\times10^{-11}$~\cite{li2019transport} &  1.84 & 4 &  \\
TFSI$^-$ & 7.9$\times10^{-10}$~\cite{li2019transport} &  2.3$\times10^{-11}$~\cite{li2019transport} & 162.81~\cite{maglic2022molovol} & 3 &  \\
Water & 23.2$\times10^{-10}$~\cite{kim2021dynamic} & 11.0$\times10^{-11}$~\cite{kim2021dynamic} & 20.18~\cite{maglic2022molovol} & 1 &  \\
\textbf{Water-in-LiOTf} &  &  &  &  &  4.22 \\
Li$^+$ & 9.88$\times10^{-10}$ & 4.75$\times10^{-11}$~\cite{horwitz2020mobility} & 1.84 & 4 &  \\
OTf$^-$ & 9.55$\times10^{-10}$ & 2.55$\times10^{-11}$~\cite{horwitz2020mobility} & 86.06~\cite{maglic2022molovol} & 3 &  \\
Water & 24.3$\times10^{-10}$ & 12.0$\times10^{-11}$~\cite{horwitz2020mobility} & 20.18~\cite{maglic2022molovol} & 1 &   
\end{tblr}
\end{table}

\begin{table}
\caption{Dielectric permittivity parameterization for the cluster effective medium theory's predictions. These values were recorded at 25$^\circ$C except for the Water-in-LiOTf measurements, which were recorded at room temperature.}
\label{tab:Param2}
\centering
\begin{tblr}{
  cells = {c},
  vline{2-6} = {1}{},
  vline{-} = {2-3}{},
  hline{1} = {2-5}{},
  hline{2-4} = {-}{},
}
  & $\epsilon_r^\circ$ & $\epsilon_r^\bullet$ & $\epsilon_r^*$ & $\epsilon_r^\dagger$ \\
\textbf{Water-in-LiTFSI} & 78.61~\cite{kim2021dynamic} & 15.54~\cite{kim2021dynamic} & 52.52 & 5 \\
\textbf{Water-in-LiOTf} & 78.96~\cite{asaki2002dielectric} & 5.48 (fitted)~\cite{asaki2002dielectric} & 52.64 & 5 
\end{tblr}
\end{table}

\newpage

\subsection{Dielectric Permittivity}
\begin{figure}[h!]
     \centering
     \includegraphics[width= 1\textwidth]{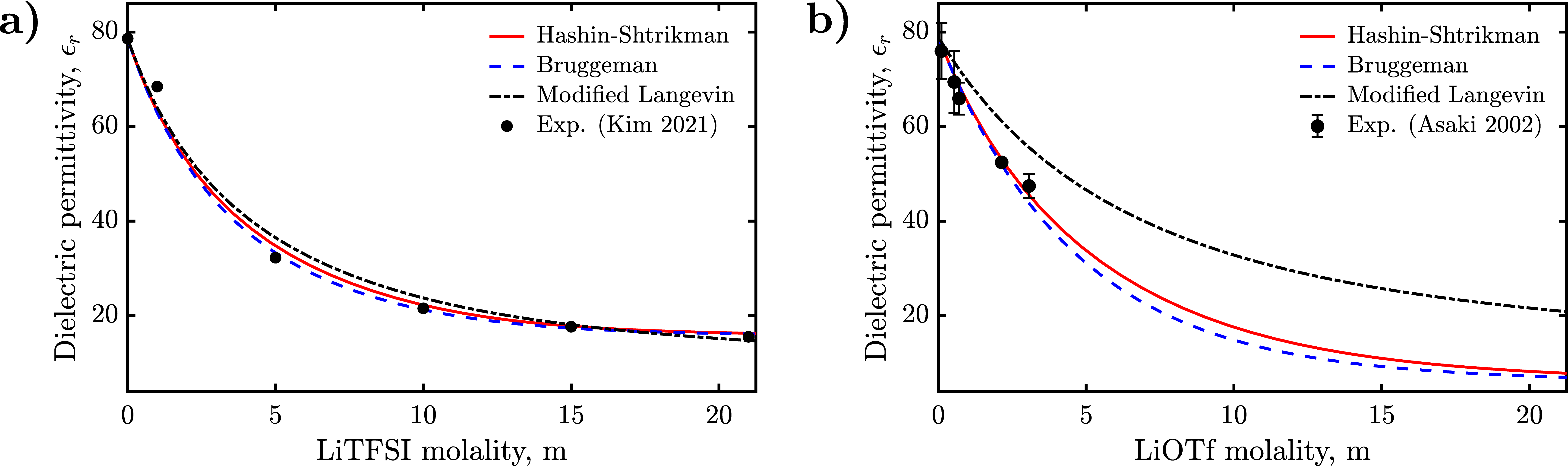}
     \caption{Dielectric permittivity in concentrated electrolytes. (a) Compares the framework's predicted relative dielectric permittivity for Water-in-LiTFSI to experimental measurements~\cite{kim2021dynamic}. These predictions are partially studied in the companion paper~\cite{Compan_PRL}. (b) Examines the framework's predicted relative dielectric permittivity for Water-in-LiOTf against experimental measurements~\cite{asaki2002dielectric}. The framework is parameterized as shown in Table~\ref{tab:Param1} and Table~\ref{tab:Param2}. Furthermore, the framework is applied at 25$^\circ$C to align with the experimental measurements.}
     \label{fig:DIE}
\end{figure}

A critical macroscopic property of electrolytes is the dielectric permittivity. This property governs how a medium polarizes in response to an electric field. Therefore, the dielectric permittivity underpins the energy density in super-capacitors and influences battery operation. In this section, we examine how the physically consistent MFAST-CEM framework employing the Hashin \& Shtrikman upper bound, the Bruggeman, and the Modified Langevin approaches perform at predicting the relative dielectric permittivity for Water-in-LiTFSI \& Water-in-LiOTf shown in Figure~\ref{fig:DIE} compared against existing experimental measurements~\cite{kim2021dynamic,asaki2002dielectric}. Here, the three approaches are expected to accurately capture the environments observed as the highly polarizable regions should be connected with the inclusion of the less polarizable regions. This structure is observed experimentally as the water rich channels present are connected pathways that should contain more free water~\cite{borodin2017liquid}.

The predictions from the MFAST-CEM framework and experimental data for the relative dielectric permittivity for Water-in-LiTFSI are shown in Figure~\ref{fig:DIE}.a)~\cite{kim2021dynamic}. Experimentally, we observe a decaying profile from the pure water state of $\epsilon_r\sim80$ to $\epsilon_r\sim15$ in the super-concentrated solution at 21 m~\cite{kim2021dynamic}. In all three approaches evaluated, the framework is able to quantitatively capture the experimental measurements. Specifically, we see that the Hashin \& Shtrikman upper bound and the Bruggeman approaches tend to closely align with the experimental dielectric permittivity. The modified Langevin approach yields similar predictions to the two-regions approaches in capturing the experimental dielectric permittivity measurements. However, the modified Langevin approach more noticeable overpredicts the dielectric permittivity at moderately concentrated conditions. 

The framework's predictions and experimental data for the dielectric permittivity for Water-in-LiOTf are shown in Figure~\ref{fig:DIE}.b)~\cite{asaki2002dielectric}. In this case, experiments show the relative dielectric constant decay from the pure water state of $\epsilon_r\sim80$ to $\epsilon_r\sim47$ at 3.4 m~\cite{asaki2002dielectric}. Thus, the three approaches can quantitatively capture the decaying dielectric permittivity. For the region with experimental measurements, the Hashin \& Shtrikman upper bound and the Bruggeman approaches closely align with the experimental dielectric permittivity. However, the modified Langevin approach performs noticeably worse leading to an overprediction of the experimental dielectric permittivity. Note, that the two-region approaches use a fitted concentrated dielectric permittivity value for Water-in-LiOTf, unlike the modified Langevin approach.

Across both Water-in-LiTFSI and Water-in-LiOTf, we observe that the MFAST-CEM framework quantitatively predicts the relative dielectric permittivity over a wide range of molalities. Moreover when super-concentrated dielectric permittivity measurements are absent, the modified Langevin MAST-CEM framework can be employed for simple systems without fitting. This adaptability highlights the robustness of CEM theory. Furthermore, this ability to create simplified models needing less parameters could be useful for preliminary characterization. Accounting for the effects of ion pairing and rigorous parameterization of the associated solvent's dielectric permittivity should be explored to further refine these predictions. However in the case of the modified Langevin approach, the approach is expected to break down when complex structuring is present. For the application of other variants of the CEM theory, see the SI~\cite{SI}.

\subsection{Diffusivity}

Understanding the molecular diffusivity can provide keen insight into species transport through electrochemical systems. For the results connected to predicting the diffusivities, we examine the performance of the physically consistent MFAST-CEM framework approaches, i.e. the Hashin \& Shtrikman upper bound and Bruggeman approaches with hopping. These effective medium theories are expected to accurately capture the diffusion environments as previous studies have shown the presence of connected regions of high mobility with inclusions of clusters blocking motion~\cite{borodin2017liquid}. Here, we consider the MFAST-CEM framework's ability to predict the molecular diffusivities for Water-in-LiTFSI and Water-in-LiOTf using the first proposed mechanism as shown in Figure~\ref{fig:Diff_Scheme}.a). These predictions are compared against previous molecular diffusion experimental measurements~\cite{li2019transport,kim2021dynamic,horwitz2020mobility}. 

\begin{figure}[h!]
     \centering
     \includegraphics[width= .7\textwidth]{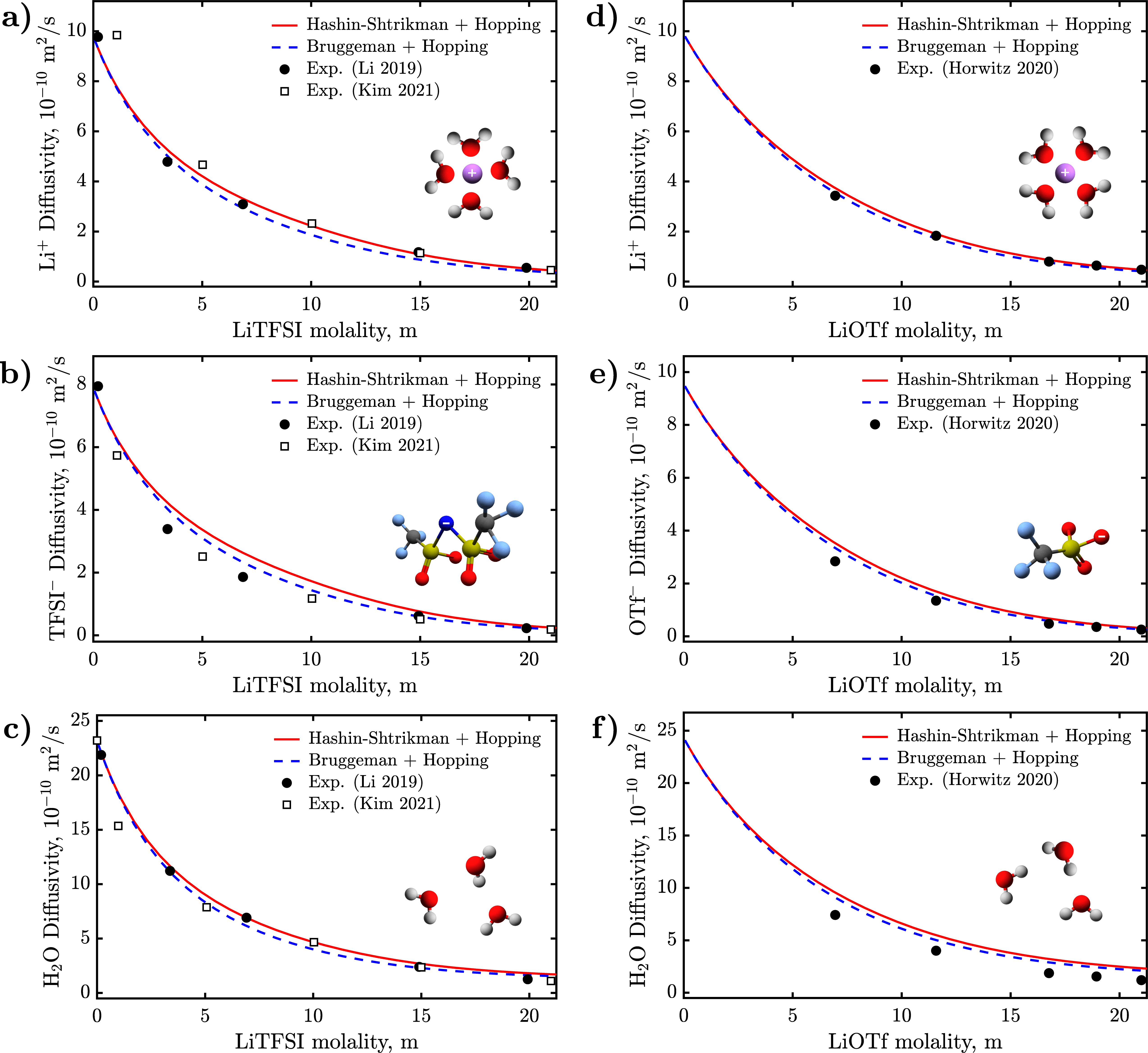}
     \caption{Molecular diffusivity of concentrated electrolytes. (a-c) Displays the MFAST-CEM framework's predictions with the Hashin \& Shtrikman upper bound and the Bruggeman approaches with hopping for the molecular diffusivity of  Li$^+$, TFSI$^-$, and H$_2$O, respectively, from the dilute to super-concentrated regimes compared against experimental data~\cite{li2019transport,kim2021dynamic}. These predictions are highlighted in the companion paper~\cite{Compan_PRL}. (d-f) Shows the MFAST-CEM framework's predictions with the Hashin \& Shtrikman upper bound and the Bruggeman approaches with hopping for the molecular diffusivity of Li$^+$, OTf$^-$, and H$_2$O, respectively, from the dilute to super-concentrated regimes compared against experimental data~\cite{horwitz2020mobility}. The framework is parameterized as shown in Table~\ref{tab:Param1} and modeled at 25$^\circ$C in line with the experimental measurements.}
     \label{fig:Diff}
\end{figure}

The experimental measurements~\cite{li2019transport,kim2021dynamic} and the framework's predictions are respectively shown for the molecular diffusivity of Li$^+$, TFSI$^-$, and H$_2$O in Water-in-LiTFSI over a range of molalities in Figure~\ref{fig:Diff}.a,b,c). The experimental Li$^+$'s diffusivity decays from 9.8$\times$10$^{-10}$ m$^2$/s at 0.2 m to 5.5$\times$10$^{-11}$ m$^2$/s around 20 m as shown in Figure~\ref{fig:Diff}.a). Both the Hashin \& Shtrikman upper bound and the Bruggeman MFAST-CEM framework approaches quantitatively predict these profiles as seen in Figure~\ref{fig:Diff}.a). Experimentally the TFSI$^-$'s diffusivity decays from 7.9$\times$10$^{-10}$ m$^2$/s at 0.2 m to 2.3$\times$10$^{-11}$ m$^2$/s around 20 m as displayed in Figure~\ref{fig:Diff}.b). Additionally, in Figure~\ref{fig:Diff}.b) both the MFAST-CEM framework's predictions quantitatively capture the decaying profile of TFSI$^-$'s diffusivity over a wide range of molalities. In experiments H$_2$O's diffusivity decays from 23.2$\times$10$^{-10}$ m$^2$/s in pure water to 11.0$\times$10$^{-11}$ m$^2$/s around 21 m as shown in Figure~\ref{fig:Diff}.c). Once again, the MFAST-CEM framework's predictions are capable of quantitatively capturing the decaying diffusivity of H$_2$O as displayed in Figure~\ref{fig:Diff}.c). Throughout the MFAST-CEM framework's predictions, the Bruggeman based predictions decay slightly faster than the Hashin \& Shtrikman upper bound based predictions.

The MFAST-CEM framework's predictions and the experimental measurements~\cite{horwitz2020mobility} respectively for the molecular diffusivity of Li$^+$, OTf$^-$, and H$_2$O in Water-in-LiOTf over a myriad of molalities are shown in Figure~\ref{fig:Diff}.d,e,f). The experimental measured Li$^+$'s diffusivity decays from 3.43$\times$10$^{-10}$ m$^2$/s at 6.95 m to 4.75$\times$10$^{-11}$ m$^2$/s around 21 m as seen in Figure~\ref{fig:Diff}.d). Here, both the Hashin \& Shtrikman upper bound and the Bruggeman MFAST-CEM framework approaches quantitatively capture Li$^+$'s diffusivity profile as displayed in Figure~\ref{fig:Diff}.d). Experimentally OTf$^-$'s diffusivity decays from 2.84$\times$10$^{-10}$ m$^2$/s at 6.95 m to 2.55$\times$10$^{-11}$ m$^2$/s around 21 m as depicted in Figure~\ref{fig:Diff}.e). Observed in Figure~\ref{fig:Diff}.e), both MFAST-CEM framework's predictions quantitatively predict the decaying profile of TFSI$^-$'s diffusivity. H$_2$O's experimentally measured diffusivity decays from 7.42$\times$10$^{-10}$ m$^2$/s at 6.95 m to 1.2$\times$10$^{-10}$ m$^2$/s around 21 m as displayed in Figure~\ref{fig:Diff}.f). For H$_2$O's diffusivity, both MFAST-CEM framework's predictions are able to quantitatively capture its decaying diffusivity profile as shown in Figure~\ref{fig:Diff}.f). Similar to Water-in-LiTFSI's diffusivity predictions, the Bruggeman based approach decays slightly faster than the Hashin \& Shtrikman upper bound based predictions.

Overall, the mean-field associating site thermodynamics with cluster effective medium framework displays its ability to quantitatively predict the trends in the molecular diffusivity over a wide range of molalities for all species in Water-in-LiTFSI and Water-in-LiOTf. Deviations between the Hashin \& Shtrikman upper bound and Bruggeman approaches with hopping based approaches can be observed with both providing quantitative predictions. Nonetheless while the MFAST-CEM framework can provide quantitative predictions for the molecular diffusivity from dilute to super-concentrated solutions, the basis for the theory's predictions are most applicable in the concentrated regime where most battery electrolytes exist. This aspect is a feature of the theory's current construction and is discussed in Section~\ref{Disc}. For other versions of the MFAST-CEM framework and alternative effective medium theory treatments for the molecular diffusivity, see the SI~\cite{SI}.

\subsection{Alternative Diffusivity Formulation}~\label{Comp}
\begin{figure}[h!]
     \centering
     \includegraphics[width = .75\textwidth]{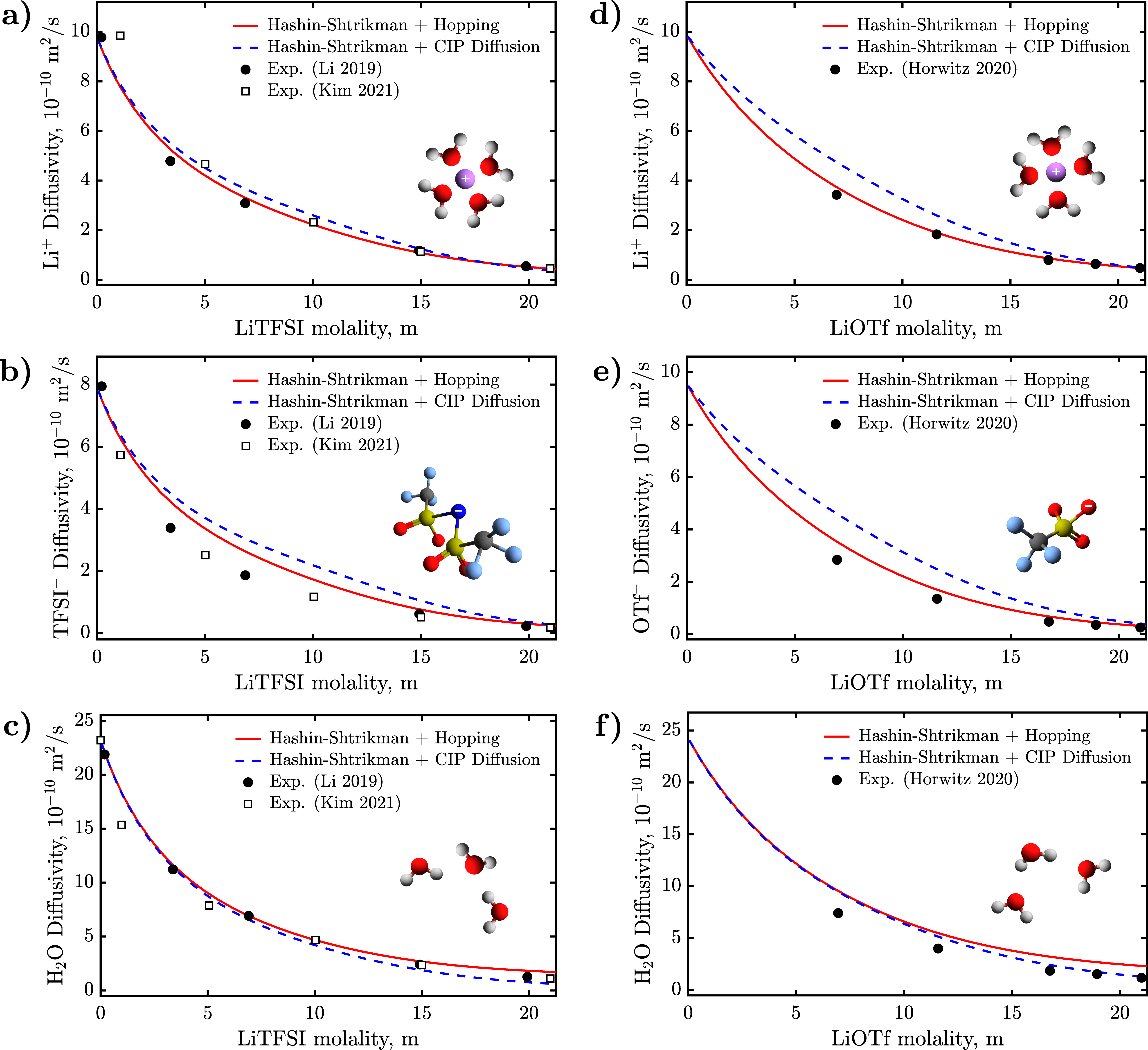}
     \caption{Molecular diffusivity of concentrated electrolytes with alternative mechanism. (a-c) Displays the MFAST-CEM framework's predictions with the Hashin \& Shtrikman upper bound and the Bruggeman approaches with hopping or contact ion pair (CIP) diffusion for the molecular diffusivity of Li$^+$, TFSI$^-$, and H$_2$O, respectively, from the dilute to super-concentrated regimes compared against experimental data~\cite{li2019transport,kim2021dynamic}. (d-f) Shows the MFAST-CEM framework's predictions with the Hashin \& Shtrikman upper bound and the Bruggeman approaches with hopping or contact ion pair (CIP) diffusion for the molecular diffusivity of Li$^+$, OTf$^-$, and H$_2$O, respectively, from the dilute to super-concentrated regimes compared against experimental data~\cite{horwitz2020mobility}. The framework is parameterized as shown in Table~\ref{tab:Param1} with $D_{\pm|CIP}^\circ=D_-^\circ$ and modeled at 25$^\circ$C in line with the experimental measurements.}
     \label{fig:Comp}
\end{figure}

As discussed above, the first potential mechanism accounting for the vehicular diffusion of free species and the structurally diffusion through hopping of once bound species quantitatively captures the molecular diffusion. However, one cannot prove without additional information that the proposed mechanism's quantitative predictions are unique. Here, we consider how the second proposed mechanism of free species and contact ion pairs undergoing vehicular diffusion compares to the first proposed mechanism for both Water-in-LiTFSI \& Water-in-LiOTf in Figure~\ref{fig:Comp}. Again, we apply the variables shown in Table~\ref{tab:Param1} applied at 25$^\circ$C. For the second proposed mechanism the only diffusion parameters used will be $D_i^\circ$. Furthermore as the anion dilute diffusivity is the slowest, we naively set $D_{\pm|CIP}^\circ=D_-^\circ$. For simplicity, we analyze how the Hashin-Shtrikman upper bound performs using the two proposed mechanisms.

The experimental measurements~\cite{li2019transport,kim2021dynamic} and the MFAST-CEM framework's predictions for both mechanisms are respectively shown for the molecular diffusivity of Li$^+$, TFSI$^-$, and H$_2$O in Water-in-LiTFSI over a range of molalities in Figure~\ref{fig:Comp}.a,b,c). The second proposed mechanism decays in a similar fashion to the first proposed mechanism for all the species molecular diffusivities as shown in Figure~\ref{fig:Comp}.a,b,c). The similar decay results in the second proposed mechanism also quantitatively capturing the trends in the experimental measurements. The MFAST-CEM framework's predictions and the experimental measurements~\cite{horwitz2020mobility} respectively for the molecular diffusivity of Li$^+$, OTf$^-$, and H$_2$O in Water-in-LiOTf over a myriad of molalities are shown in Figure~\ref{fig:Diff}.d,e,f). The second proposed mechanism decays in a similar fashion to the first proposed mechanism for all the species as demonstrated in Figure~\ref{fig:Comp}.d,e,f). However, the second proposed mechanism decays slower for the molecular diffusivity of Li$^+$ and OTf$^-$ resulting in the second mechanism being less predictive. Nonetheless, the second proposed mechanism is generally capable of quantitatively capturing the experimental measurements, but properly accounting for the contact ion pair diffusion is essential.

In short, both proposed mechanisms using the mean-field associating site thermodynamics with cluster effective medium framework display the ability to quantitatively predict the trends in the molecular diffusivity over a wide range of molalities for all species in Water-in-LiTFSI and Water-in-LiOTf. There exists slight deviations between the two perspectives, but both are capable of quantitative predictions. Additionally, the second proposed mechanism requires less parameterization than the first mechanism. In order to rule out and refine the proposed mechanisms, one could employ MD simulations or advanced experimental techniques to quantify the characteristic diffusivities and the exact microstates involved.

\subsection{Cation Transference Number}
\begin{figure}[h!]
     \centering
     \includegraphics[width= 1\textwidth]{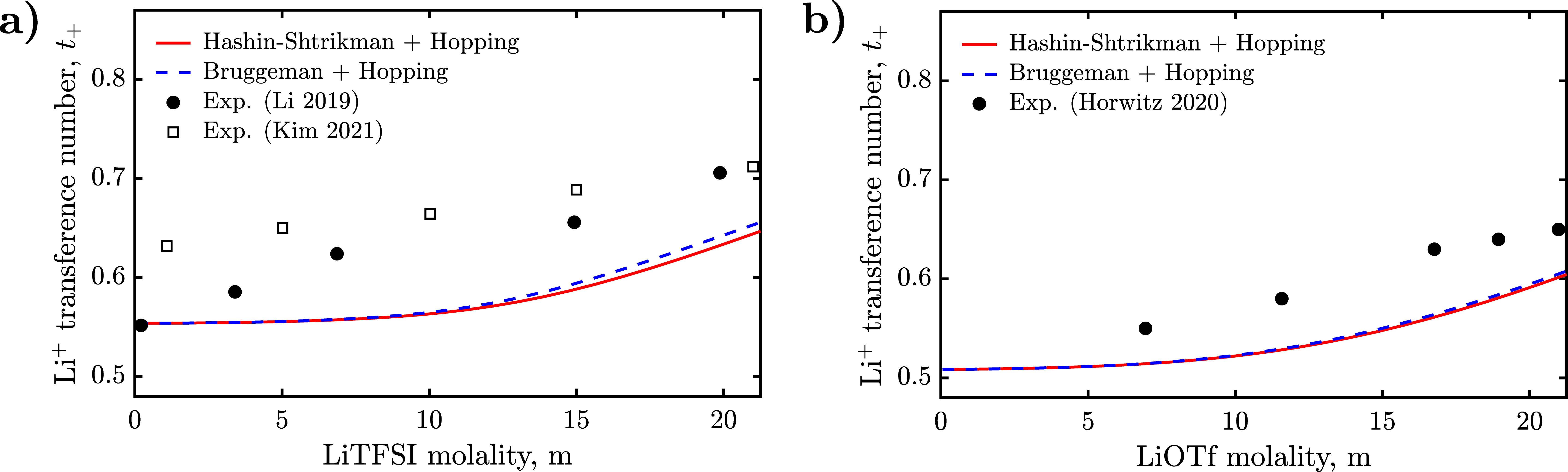}
     \caption{Li$^+$ transference number. (a) Shows the mean-field associating site thermodynamics with cluster effective medium framework's predictions for the Hashin \& Shtrikman upper bound and Bruggeman approaches with hopping for the Li$^+$ transference number in Water-in-LiTFSI against experimental measurements~\cite{li2019transport,kim2021dynamic}. (b) Compares the framework's predictions for the Hashin \& Shtrikman upper bound and Bruggeman approaches with hopping for the Li$^+$ transference number in Water-in-LiOTf against experimental measurements~\cite{horwitz2020mobility}. The framework is parameterized as shown in Table~\ref{tab:Param1} and modeled at 25$^\circ$C in line with the experimental measurements.}
     \label{fig:CTN}
\end{figure}

Transference numbers are another informative metric for electrolyte design representing how much of the total ionic current is carried by a specific species. For our analysis here, we focus on the Li$^+$ transference ($t_+$) using the first mechanism's perspective. Unfortunately, experimentally determining transference numbers can be difficult as there are multiple experimental procedures for obtaining them. This variation in methods leads to a distribution in the measurements. However, they all display similar qualitative trends. In this section, we probe how the physically consistent MFAST-CEM framework with the Hashin \& Shtrikman upper bound and the Bruggeman models perform at capturing the cation transference number of Water-in-LiTFSI \& Water-in-LiOTf, as shown in Figure~\ref{fig:CTN}.

The MFAST-CEM framework's predictions and two sets of experimental data for Li$^+$ transference number for Water-in-LiTFSI is shown in Figure~\ref{fig:CTN}.a)~\cite{li2019transport,kim2021dynamic}. Experimentally, we observe a consistent qualitative trend: the cation transference number increases with molality. In Li \textit{et al.}'s work, they observe a quick rise before apparently slowing down around concentrated values between 7 m and 15 m before increasing again through the super-concentrated regime~\cite{li2019transport}. In the work of Kim \textit{et al.}, there is a gradual increase in $t_+$ from the dilute regime to the super-concentrated regime~\cite{kim2021dynamic}. Overall in both these data sets, the Li$^+$ transference number appears to increase with LiTFSI molality. From our framework's predictions, the $t_+$ appears to stay roughly constant till around 7.5 m where it begins to increase gradually. This prediction is seen in both the Hashin \& Shtrikman upper bound and Bruggeman with hopping approaches qualitatively capturing the experimental measurements. The Bruggeman approach does increase slightly faster than the Hashin \& Shtrikman approach. 

The MFAST-CEM framework's predictions and experimental measurements for the Li$^+$ transference number for Water-in-LiOTf is shown in Figure~\ref{fig:CTN}.b)~\cite{horwitz2020mobility}. In this case, the cation transference number experimentally appears to gradually increase before beginning to saturate after 17 m~\cite{horwitz2020mobility}. Both formulations of the MFAST-CEM framework predict the $t_+$ to increase slowly at first, but with an increasing rate as molality increases. Similar to before, the Bruggeman approach increases slightly faster than the Hashin \& Shtrikman approach. Once again, our framework is able to qualitatively capture the increasing trend of the Li$^+$ transference number with molality for Water-in-LiOTf.

Overall, the framework is capable of qualitatively capturing the trends in the cation transference number over a wide range of molalities. Furthermore, the framework potentially has the capability to quantitatively capture the profile in the transference number. The difference in the Hashin \& Shtrikman and the Bruggeman approaches predictions emerges from the inclusion of hopping. For other versions of the MFAST-CEM framework and other effective medium theory treatments for the cation transference number, see the SI~\cite{SI}.

\section{Discussion}\label{Disc} 
The role of molecular clusters in understanding transport and kinetics has been long explored. Cluster effective medium (CEM) theory provides a simple perspective behind the potential connection between the molecular clusters in concentrated electrolytes predicted by short-range molecular associations and compositional variations in macroscopic properties. The theory shows a capability to provide quantitative predictions for dielectric permittivity and molecular diffusivity over a wide range of concentrations by parameterizing the system with data from simple experiments, molecular structure, and molecular-level interactions. The robustness of cluster effective medium theory in conjunction with the mean-field associating site thermodynamics theory to capture these macroscopic properties suggests the underlying and informative nature of the Gibbs free energy of cation association. This connection is established through the formalization of the mean-field associating site thermodynamics (MFAST) theory creating a framework. Moreover, CEM theory should be naturally extendable to other macroscopic properties given proper identifications of domains and contribution modes. This idea of the effective local environments' role on transport, which lies at the heart of CEM, has existed for a while. For instance, this idea has been recently discussed in terms of using MD simulations using Stefan-Maxwell diffusivities to understand transport for LiPF$_6$ in 1:1 EC:EMC~\cite{fang2023quantifying}. 

Even with CEM theory's utility and robustness, the MFAST-CEM framework still has its limitations and approximations. In the dilute regime, long-range Coulombic interactions are the dominant interactions compared to the short-range interactions. Therefore, the current formulation of the mean-field associating site thermodynamics theory is expected to break down when changing from concentrated to dilute solutions. Potentially, this deviation can be corrected for by a unified MFAST theory that can account for both the long- and short-range interactions. The limitation of the theory being designed around concentrated solutions on its macroscopic predictions is partially alleviated in the MFAST-CEM framework as the CEM theory being parameterized by dilute experimental measurements. Therefore, the MFAST-CEM framework has a weak form of asymptotic matching that may allow for its predictions to be quantitative even in the dilute regime. Note, that this treatment does not match beyond the limiting dilute properties. Thus, deviations from the predicted macroscopic properties in the dilute regime can occur. Theoretically, one could reduce this gap by expanding MFAST to account for both long- and short-range interactions, supporting its robust application from the dilute to concentrated regimes.  

In terms of the approximations, each macroscopic property has its own set of approximations. Accounting for coupled fluxes and collective behaviors would significantly enhance the CEM theory's complexity and the difficulty in parameterizing and using it. For the diffusivity, the approximations neglect some of the coupled-fluxes and focus on the leading-order mobile species engaging in molecular transport. For the dielectric permittivity in the two-component approaches, the major approximation comes from treating all ionic species and associated solvent as a single type of inclusion with an effective dielectric permittivity. Fundamentally, the different clusters and solvation structures will contribute uniquely to the effective dielectric permittivity. In the modified Langevin approach, there are two main simplifications. First, there are the inherent simplifications from the Langevin perspective such as neglecting the higher-order dipole interactions, e.g. the dipole-dipole interactions. Therefore, additional care would be required to extend this methodology to solvents that display collective structuring. For instance, acetonitrile has been shown to have antiparallel structuring in both pure solutions and in electrolytes~\cite{stoppa2015dielectric,lundin2021structure}. This approximation is compounded by treating the strength of the associated dipole moments as independent of being coordinated. Second as it is well-known that contact ion pair and solvent-separated ion pair can display distinct dipole moments, treating the ionic species as having a constant dielectric permittivity is a simplification. Therefore, the dielectric permittivity contributions from the short-range ionic associations and higher-order collective structures are currently neglected. Additionally, characterizing the ions' dielectric contribution with experiments or molecular dynamics simulations provides a challenge. 

In all the approximations introduced, the tradeoff is the same: accounting for the higher-order contributions requires more sophisticated approaches and parameterizations. This balance between accessibility and physical fidelity is a common theme in theory. The strength of CEM theory, even with its approximations, could be a result of error cancellation. For example we neglect the coupled fluxes in the diffusivity predictions, meaning that the theory should overpredict the diffusivity. Additionally as we neglect both the vehicular and structural transport contributions from the multi-ion clusters, the theory should underpredict the diffusivity. These two approximations contribute oppositely to the theory's error; hence, the theory could be benefiting from error cancellation. Moreover, certain coupled fluxes can be directly accounted for in CEM theory through the microscopic modalities. This capability is shown in this work when predicting water's molecular diffusivity as water associated to cations are dragged along by cation motion. Therefore, some of the coupled fluxes between solvent motion and cation motion can be directly incorporated. Overall, CEM theory has shown that identifying the core underlying modes of macroscopic properties and their effective domains can enable quantitative predictions.

The assumption of “pure phase” physical properties remains fundamental to all CEM theory predictions. Experimentally determining these parameters appears to be the clearest option; however, developing or incorporating microscopic mechanistic pictures of the dynamic process could provide more robust foundations. From the MFAST-CEM framework's quantitative predictions for the dielectric permittivity and molecular diffusivity, these “pure phase” properties appear to exist. Naturally, these findings raise many questions for future studies. Future investigations could explore the conditions for the existence of “pure phase” properties. Furthermore, rigorously defining these properties on the molecular-scale would provide keen insights. Once defined on the molecular-scale, one can develop and evaluate a self-consistent field theory of these “pure phase” properties. This refinement would incorporate how the molecular environment determines the “pure phase” properties. In this work, the “pure phase” properties are treated by parameterization in limiting conditions. Another set of future investigations could focus on the usage of the classical continuum effective medium theory in CEM. For example by probing the role of the microstructure and the limitations of these continuum approaches on the molecular-scale, these investigations could provide fundamental insights into why and when these continuum theories hold for CEM.

\subsection{Implications}

Designing electrolytes from molecular-level information is challenging. Typically, electrolytes for batteries are designed using heuristic rules and trial-and-error. Therefore, identifying key features that can be used to characterize electrolytes is essential to make the most of high-throughput experimentation. As the MFAST-CEM framework demonstrates, the Gibbs free energy of cation association with simple experimental parameters and molecular information provides quantitative predictions for a wide range of macroscopic properties using experimentally determined limiting values. This finding suggests that the Gibbs free energy of associations with supporting information of the molecular size and structure can predict macroscopic properties. Thus, this finding also highlights how these features could be ideal for electrolyte characterization in high-throughput experimental protocols. Furthermore, the creation of these feature-labeled data sets could employ large-scale data methodologies, such as machine learning, to support rational design. We believe that designing experimental protocols to determine critical physics-informed features, such as the Gibbs free energy of association, remains the key to capturing these macroscopic properties and supporting rational design.

Currently, the Gibbs free energy of associations are typically obtained from molecular dynamics simulations. These simulations can be costly, especially due to the need for benchmarking and the development of adequate force fields. There has been recent progress in experimentally determining these equilibrium constants. In Skiba \textit{et al}., they were able to extract the equivalent of the ratio of equilibrium constants from correlated calorimetric and potentiometric titrations~\cite{skiba2025correlated}. The drawback of this protocol is that it can only currently be used for mixed solvent systems with strong differences in solvent solvation preferences. Overall, we believe developing more experimental protocols would be valuable to support electrolyte characterization and rational design.

The connective nature of the Gibbs free energy of associations to macroscopic properties such as dielectric permittivity and molecular diffusivity shows a consistent connection to molecular-level interactions. Natural extensions of CEM theory to thermal conductivity and other properties appear promising. Unfortunately, the sparse experimental data is a current barrier. Expanding experimental data sets of these macroscopic properties for concentrated electrolytes is critical for future testing and understanding. Furthermore, investigating the temperature variations across these macroscopic properties could provide novel insights and support robust electrolyte design. 

The MFAST-CEM framework produces quantitative predictions for select effective macroscopic properties that satisfy a “gradient-driven flux law.” However, there exists other important macroscopic properties that do not satisfy a “gradient-driven flux law.” Therefore, one might be able to develop models to connect CEM's predictions to related macroscopic properties. 

\subsection{Model Selection and Application}

In this work, we focus on using CEM theory to account for the different modalities and how local structuring can define regions over which one can average. In terms of diffusivity, this effect emerges via accounting for both vehicular and structural diffusion. The adaptive nature of CEM theory allows it to account for various modalities of the macroscopic properties to be incorporated. This adaptability is highlighted in the SI where the simple vehicular, the hindered vehicular, and the hopping MFAST-CEM framework approaches are compared~\cite{SI}. In general, these various approaches can provide quantitative predictions of macroscopic properties. An example of its tunable accuracy is shown for the dielectric permittivity predictions. The modified Langevin approach can provide initial quantitative predictions with the solvent dielectric permittivity when a concentrated solution dielectric permittivity is unknown. Overall, refined experimental measurements or molecular dynamics simulations for dielectric permittivity and molecular diffusivity could be used to test these hypotheses further and to support the identification of the various domains and modalities. This examination would be informative for the nature of hindered transport compared to structural diffusivity as well as for understanding the various dielectric contributions beyond the free solvent's characterization.

The robust variety of CEM theory approaches available raises the question of model selection. As shown in the SI, choosing an underlying effective medium theory that aligns with the expected local solvation environments is critical for obtaining reasonable macroscopic predictions~\cite{SI}. Beyond this structural information, access to grounded experimental parameters is the clear next consideration. Additionally, accounting for only dilute properties can also provide meaningful predictions. This basis supports CEM theory for the initial characterization of understanding of macroscopic properties. However if concentrated measurements are also known, the more refined versions of the theory can be implemented to improve its predictions. This adaptability suggests that CEM theory can be used for high-throughput experimentation avoiding the need to test concentrated solutions as it only requires dilute experimental properties to provide a rough prediction of macroscopic properties. Moreover, CEM theory's adaptability suggests that having rapid and robust experimental methods for acquiring the Gibbs free energy of associations will be critical for enabling its widespread application.

An overarching challenge in CEM theory is the unique identification of domains and their “pure phase” physical properties. Further investigations through molecular dynamic simulations or advanced experimental techniques could help to illuminate trends and features of these “pure phase” physical properties. Nonetheless the current implementation of the MFAST-CEM framework enables the prediction of the variations of essential macroscopic properties from molecular-level interactions. Expanding the MAST-CEM framework could eliminate alternative mechanisms and provide deeper insights into the molecular-level origins of critical macroscopic properties in concentrated electrolytes. Similarly, developing and incorporating microscopic theories of the dynamic process that influence “pure phase” properties could provide clear foundations for their existence.

\section{Conclusion}
In this paper, we present a detailed formulation and discussion of cluster effective medium (CEM) theory and mean-field associating site thermodynamics (MFAST) theory that create the MFAST-CEM framework. Through our examination, we establish a general theory connecting short-range associations to macroscopic properties for concentrated electrolytes. The fundamental picture of cluster effective medium (CEM) theory is grounded in understanding the local distribution of solvation environments and how those microstates can define unique contribution modes and/or regions of effective macroscopic properties. This construction enables the quantitative and qualitative predictions of various macroscopic properties from molecular-level information with experimentally determined parameters. Here, the MFAST-CEM framework is able to predict the diffusivity, cation transference number, and dielectric permittivity. Moreover, CEM theory's adaptive formulation supports its extension to other macroscopic properties such as thermal conductivity. These results emphasize the importance of short-range interactions as a feature for electrolyte characterization and the need for experimental protocols to characterize them. 

In the future, expanding data sets that quantify these interactions and macroscopic properties across variations in concentration, composition, and temperature are necessary for further development and intuition in rational electrolyte design. Even though the current MFAST-CEM framework focuses on compositional variations, it could be amendable to capture thermal variation of the macroscopic properties. Achieving the extension to thermal variations likely requires developing a temperature dependent expression for the Gibbs free energy of short-range associations and the “pure phase” properties. Overall, this simple theory with its results and implications provides a deeper look into how macroscopic properties may be underpinned by molecular-level interactions. Leveraging these insights can provide clear intuition for how electrolyte formulations can be tuned to enhance desired macroscopic properties.

\section{Acknowledgements}
D.M.M. \& M.Z.B. acknowledge support from the Center for Enhanced Nanofluidic Transport 2 (CENT$^{2}$), an Energy Frontier Research Center funded by the U.S. Department of Energy (DOE), Office of Science, Basic Energy Sciences (BES), under award \# DE-SC0019112. D.M.M. also acknowledges support from the National Science Foundation Graduate Research Fellowship under Grant No. 2141064. D.A.S. and B.M.G acknowledge support from the National Science Foundation under award number 2045868.

\newpage

\renewcommand{\figurename}{Figure}
\renewcommand{\theequation}{S\arabic{equation}} 
\renewcommand{\thefigure}{S\arabic{figure}} 
\renewcommand{\thetable}{S\arabic{table}}  

\setcounter{equation}{0}
\setcounter{figure}{0}
\setcounter{table}{0}
\setcounter{section}{0}

\begin{center}
    \section*{Supplemental Information}
\end{center}

\section{Experimental Protocol and Literature Collection}
In this work, we robustly test the cluster effective medium (CEM) theory against a myriad of macroscopic properties. Accomplishing this task required (1) experimental and molecular dynamics (MD) simulations, to parameterize the MFAST-CEM framework, and (2) experimental measurements to compare the MFAST-CEM framework's predictions against. First, parameterizing CEM theory required specific macroscopic measurements such as the dilute molecular diffusivity coefficients and the super-concentrated molecular diffusivity coefficients that can be directly experimentally measured. Additionally, the MFAST-CEM framework needs molecular properties such as the effective species volumes and functionalities. These properties can be obtained from experiments, chemical structures, MD simulations. For the concentrated electrolytes, we consider water in LiTFSI, LiFSI, \& LiOTf they were previously reported from MD simulations~\cite{mceldrew2021ion}. Here, the effective species volumes are extracted from MoloVol and the ionic radius is used for Li$^+$~\cite{maglic2022molovol}. The last critical parameter needed is the Gibbs free energy of cation association ($\Delta g_+$), which is currently determined by MD simulations and has been reported for water in LiTFSI, LiFSI, \& LiOTf~\cite{mceldrew2021ion}. Second, acquiring the macroscopic properties to compare the MFAST-CEM framework's predictions was done through previously reported experimental measurements~\cite{li2019transport,kim2021dynamic,asaki2002dielectric,horwitz2020mobility}.

\subsection{Experimental Protocol}
While many of the parameters needed for the MFAST-CEM framework have been previously reported, there still exists gaps for certain dilute molecular diffusivity measurements. Therefore to parameterize the framework, one dilute diffusivity measurement was needed: LiOTf in water at 25$^\circ$C. Here we prepared 0.1 m electrolyte samples and conducted $^1$H-NMR, $^7$Li-NMR, \& $^{19}$Li-NMR, respectively, for the water, Li$^+$, and the anion dilute diffusivity measurements.

\subsection{Literature Data}
\begin{figure}[h!]
     \centering
     \includegraphics[width= .5\textwidth]{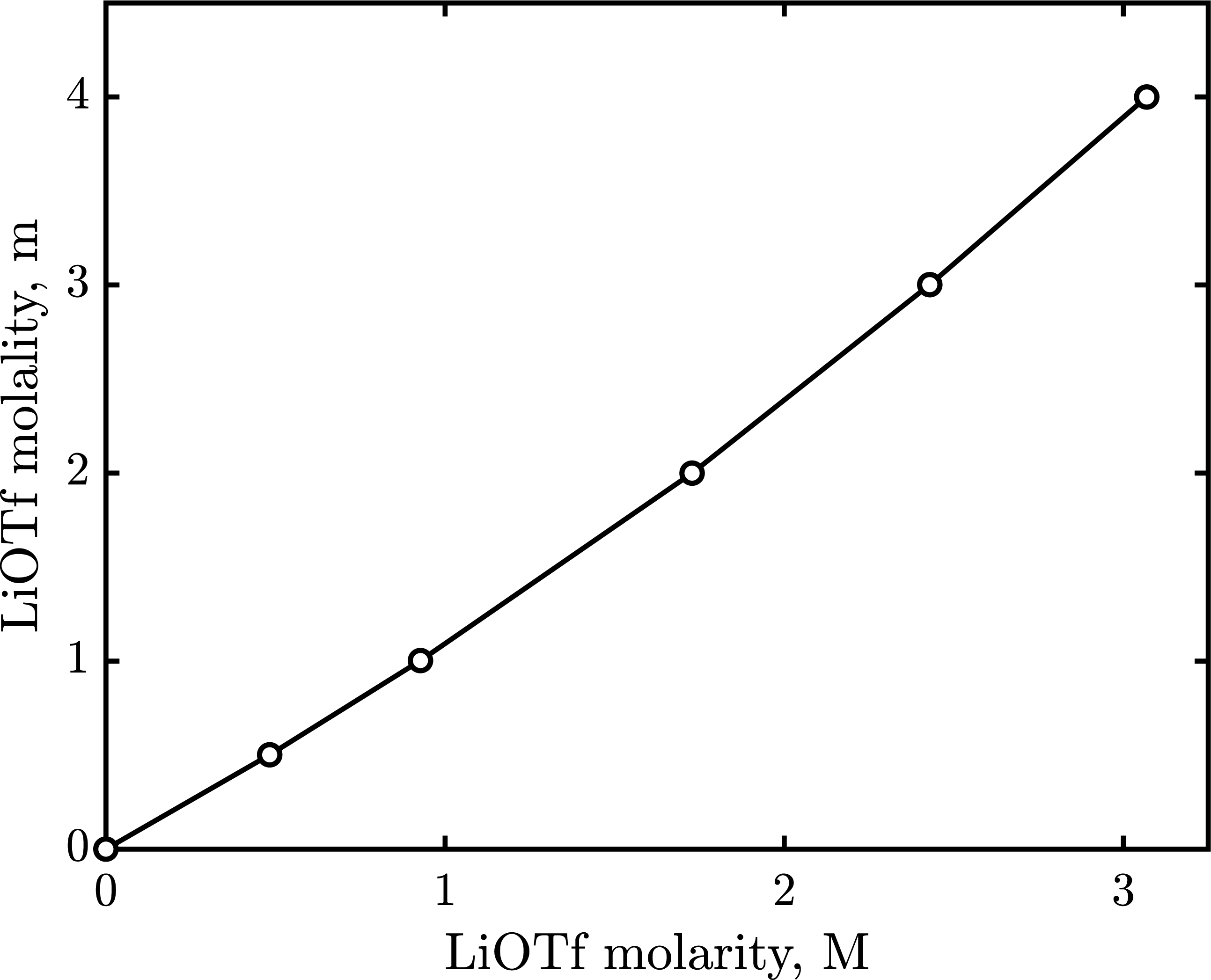}
    \caption{Molarity compared to molality of Water-in-LiOTf. The molarity was calculated by knowing the mass fraction of the solution, measuring the change in mass, and recording the extracted volume with a calibrated pipette.}
     \label{fig:LiOTf_M2m}
\end{figure}

The remaining parameters for the MFAST-CEM framework were obtained from prior literature. For some of the measurements, the values were extracted from the published plots via a digitizer~\cite{li2019transport,kim2021dynamic}. For the remaining measurements, the data was reported in tables either in the main or supplemental texts~\cite{asaki2002dielectric,horwitz2020mobility}. For the dielectric permittivity of Water-in-LiTFSI, the reported dielectric permittivity values reported in a table differed from the reported fitted parameters obtained with the dielectric relaxation spectroscopy measurements~\cite{kim2021dynamic}. In this case for all but the pure water measurement, we directly calculated the static dielectric permittivity values from their reported fitting equation and parameters. For the dielectric permittivity of LiOTf-in-Water, the concentration was reported by Asaki \textit{et al}. were in molarity~\cite{asaki2002dielectric}. Calculating the molarity at different molalities allowed us to linearly interpolate the molarities to molalities as shown in Figure~\ref{fig:LiOTf_M2m}.

\section{General Mean-Field Associating Site Thermodynamics (MFAST) Theory}
In the main text, we considered solely the mean-field associating site thermodynamics (MFAST) theory applied to Water-in-Salt Electrolytes (WiSEs); however, the theory's robustness allows it to be applied to systems with multiple salts and even solvents that can form multiple associations. Here, we will consider a system with an arbitrary number of associating species. Similarly to the main text, consider each species $i$ to have some likelihood of being associated to another species $j$ that represents the association probability ($p_{ij}$). Once again, we can assert that each species can form up to $f_i$ associations with other species and these associations are site-independent. The functionality, $f_i$, can be determined by molecular dynamics (MD) simulation, chemical intuition, or existing experimental techniques. From the site-independence, the distribution of local solvation environments, $\mathcal{P}_i(\{n_j\})$, is a multinomial distribution for all species:
\begin{equation}
    \label{C_LMD}
    \mathcal{P}_{i}(\{n_j\}) = \frac{f_{i}!}{\prod\nolimits_k{n_k!}\left(f_i-\sum_k n_k\right)!}\prod\nolimits_kp_{ik}^{n_k}\left(1-\sum\nolimits_k p_{ik}\right)^{f_+-\sum\nolimits_{k} n_k}
\end{equation}

Here, n$_j$ enumerates the number of species $j$ associated to species $i$. Analogously to the specific case shown in the main text, one can calculate the concentrations of these microstates: $c_{i|k} = c_i\mathcal{P}_{i}(k)$.

The number of associations present is a conserved quantity that provides a set of conservation equations. In general, it can be written as:
\begin{equation}
    \label{G_CoA}
    f_ic_ip_{ij} = f_jc_jp_{ji} = c_{ij}
\end{equation}

\noindent Here, $c_{ij}$ is the concentration of $ij$ associations. Building on this perspective of sites and associations, one can construct a set of mass action laws around the associated and unassociated sites. In general, it can be written as:
\begin{equation}
    \label{G_MAL}
    K_{ij} = \exp\left(-\frac{\Delta g_{ij}}{k_BT}\right)= \Gamma_{ij} \frac{c_{ij}}{c_{i\o}c_{j\o}}
\end{equation}

\noindent Here, $K_{ij}$ is the equilibrium constant, $\Delta g_{ij}$ is the Gibbs free energy of forming a short-range association between species $ij$, $\Gamma_{ij}$ is the quotient of activity coefficients, and $c_{i\o}$ is the concentration of open sites of species $i$: $c_{i\o}=f_ic_i\left(1-\sum_kp_{ik}\right)$. In previous formulations, $\Gamma_{ij}$ was set implicitly as the inverse volume of one of the species, such as the cation or solvent volume~\cite{mceldrew2020theory,mceldrew2021ion,McEldrewsalt2021,goodwin2023theory,markiewitz2024electric,markiewitz2025ionic,goodwin2025theory}. Therefore, the local solvation environment is thermodynamically governed by these short-range associations as $\Delta g_{ij} = -k_BT\ln{K_{ij}}$ is the Gibbs free energy of an $ij$ association. It is important to note that the individual Gibbs free energy of association can depend on the reference state of the system, i.e. the quotient of activity coefficient selected as well as the concentration formalism used. For example when using the sticky cation approximation with equal quotients of activity coefficients, the Gibbs free energy of cation association will be independent of the derivation of the concentration for the system. For example if converting to concentration from molality using a constant density approximation, the real concentration will differ. This difference will result in the individual Gibbs free energy of association extracted from molecular dynamics simulations varying based on the reference state, as well as the exact formulation employed. For the applications shown here, the difference between working with constant density concentration obtained through the molality and the physical concentration is not expected to play a significant role so long as the MFAST-CEM framework is consistently employed. The reason for this effect is the cancellation of terms leading to the solvent-salt mole ratio ($r_{s}=c_{solvent}/c_{salt}$) governing the application of the MFAST and CEM theories in the case of the sticky cation approximation with $\Gamma_{+-}=\Gamma_{+s}$. Hence as the constant density approximation does not change $r_s$, the effects observed are insignificant for the molecular diffusivity and dielectric permittivity. The exception to this result is discussed in Section~\ref{IA}.

To recover the formalism shown in the main text, there are two main assumptions. First, one asserts that like-species do not associate, e.g. $p_{ii}=0$ and $p_{+\oplus}=0$. Second, one assumes that the solvent-anion association are weak and can be neglected, i.e. $p_{-s}=0$. Apply these simplifications with a cation, anion, and solvent solution recovers the formulation in the main text. These assumptions are typically used for modeling concentrated electrolytes; however, they do not always hold. For example in the case of strong solvent-solvent interactions, these solvent-solvent associations may be important to take into account, i.e. $p_{ss}\neq0$ or $p_{s_1s_2}\neq0$. Similarly as there could be strong solvent-anion interactions, one may need to account for these solvent-anion associations meaning  $p_{-s}\neq0$. In the mean-field cluster distribution theories where MFAST is employed, the theories' formulations significantly simplify or restrict the systems. The first way is to treat associations that can branch ($f_i>1$) as equireactive~\cite{stockmayer1952molecular}. The equireactive simplification asserts that the strength of the branching associations are the same and independent of the specific species involved. This approach is common for theories modeling thermoreversible polymer solutions. The second way is to allow at most two species to have functionalities greater than one. For example in solvent-in-salt electrolytes, this treatment leads to the cation \& anion functionality being allowed to be greater than one and the solvent's functionality being set to one. This treatment is common for theories around concentrated electrolytes~\cite{mceldrew2020theory,mceldrew2021correlated,mceldrew2021ion,McEldrewsalt2021,goodwin2022gelation,goodwin2023theory,markiewitz2024electric,markiewitz2025ionic,goodwin2025theory}. Using either of these restrictions allows for the full enumeration of the possible structures of a cluster given the composition of the cluster. The second style of restriction is discussed in greater detail in Subsection~\ref{MFCD}.

Given the bulk concentrations, functionalities, the quotient of activity coefficients, and a set of equilibrium constants or the Gibbs free energy of associations, one can back out the association probabilities and solve for the local cluster distributions using the set of equations \eqref{G_CoA}-\eqref{G_MAL}. However, solving these systems of equations can be complex given the number of unknowns; therefore, various approximations can be utilized to simplify the calculations. The common ones can be classified into two groups: local solvation constraints and interaction constraints. In the local solvation constraints, there is the idea that certain ions, such as cations, will always have a full solvation shell, i.e. $\sum_k p_{ik} = 1$. In the interaction constraints, there is the idea that certain interactions can be negligible, such as solvent-solvent or solvent-anion interactions. In this case when the short-range interactions are neglected, the probabilities are set to zero, i.e. $p_{-s} = 0$. Applying these approximations leads to a different set of equations; and in the case of the local solvation constraints ($\sum_k p_{ik} = 1$), these approximations create pairs of singularities that are resolved by dividing a singular mass action law by its pair. One example of this singularity cancellation was shown in the main text. Lastly, the quotient of the activity coefficients is typically selected to be one constant for simplicity, thereby removing the large number of unknowns it could introduce. The reason for the quotient of activity coefficients being selected as the inverse volume of a single species comes from previous formulations viewing the system as incompressible (constant density) and on a lattice~\cite{mceldrew2020theory,mceldrew2021ion,McEldrewsalt2021,goodwin2023theory,markiewitz2024electric,markiewitz2025ionic,goodwin2025theory}; this formalism is discussed in greater detail later on.

In the case of WiSEs considered here under the sticky cation approximation, the association probabilities can be solved for explicitly as a function of $K_+=\exp(-\Delta g_+/k_BT)$, the functionalities ($f_i$), and the solvent-salt mole ratio ($r_{s}=c_{solvent}/c_{salt}$), by first solving for $p_{+-}$:
\begin{equation}
    \label{Analytic_Prob_ppm}
    p_{+-} = \frac{f_sr_s-f_++K_+\left(f_++f_-\right)-\sqrt{\left(K_+\left(f_--f_+\right)+f_sr_s+f_+\right)^2+4\left(K_+-1\right)f_+f_sr_s}}{2\left(K_+-1\right)f_+}
\end{equation}

\noindent By invoking the sticky cation approximation, one can calculate $p_{+s}=1-p_{+-}$. Additionally through the conservation of associations, we can obtain $p_{-+}=f_+p_{+-}/f_-$ and $p_{s+} = f_+p_{+s}/f_sr_s$. Note that working in the solvent-salt mole ratio isolates the variations in concentration and temperature to $K_+$, i.e. the exponential of the product of Gibbs free energy of cation association \& the inverse temperature. Additionally, the molecular functionalities could also be temperature and concentration dependent; however, their dependence is expected to have a much weaker dependence than $K_+$'s.

\subsection{Connection to Mean-Field Cluster Distribution Theories}~\label{MFCD}
The mean-field associating site thermodynamics (MFAST) theory has been indirectly around for some time as a critical element to various previous theories from polymer science to ion aggregation~\cite{flory1953principles,stockmayer1943theory,stockmayer1952molecular,tanaka1989,tanaka1990thermodynamic,tanaka2002}. However, here we have emphasized its utility not solely as a part of a larger theory but as a theory onto itself. This perspective shift for concentrated electrolytes is best seen in the context of ``Theory of ion aggregation and gelation in super-concentrated electrolytes" by McEldrew \textit{et al.}~\cite{mceldrew2020theory}, where it is used solely to provide the fraction of bare species for use in calculating the cluster distribution. In this work, they calculate the entire cluster distribution function. This calculation requires asserting that the distribution of multi-ion clusters decorated by solvent molecules has no loops and follows a Cayley-tree distribution. Therefore, it was necessary to apply additional restrictions to the approach such as: only one type of associating cation and anion, solvents that are solely decorative ($f_s=1$), the solution is incompressible, and no loops can be present. From their approach, the gelation point and structuring of these bulk Water-in-Salt Electrolytes can be obtained. Furthermore, recent developments by McEldrew \textit{et al}., Goodwin \textit{et al}., and Markiewitz \textit{et al}. have enabled the extension of this specific approach to Salt-in-Ionic Liquids and conventional battery electrolytes in the bulk and in the electric double layer~\cite{mceldrew2020theory,mceldrew2021correlated,mceldrew2021ion,McEldrewsalt2021,goodwin2022gelation,goodwin2023theory,markiewitz2024electric,markiewitz2025ionic,goodwin2025theory}. This class of theories from polymer science to ion aggregation, given their shared perspective, we refer to as mean-field cluster distribution theories~\cite{flory1953principles,stockmayer1943theory,stockmayer1952molecular,tanaka1989,tanaka1990thermodynamic,tanaka2002,mceldrew2020theory,mceldrew2021correlated,mceldrew2021ion,McEldrewsalt2021,goodwin2022gelation,goodwin2023theory,markiewitz2024electric,markiewitz2025ionic,goodwin2025theory}. However, these kinds of approaches are still restricted by those initial assumptions. For example to handle the ionic liquid cation present in Salt-in-Ionic Liquids, the ionic liquid cation was treated as undergoing regular solution interactions with the anions and restricted from forming associations. These restrictions motivated a more robust approach capable of handling a broader range of concentrated electrolytes. Additionally when working with concentrated electrolytes that satisfy the restrictions seen in the mean-field cluster distribution theories, analogous equations such as the cluster distribution function, proximity to gelation, and length scale of aggregates can be derived.

\subsection{Incompressibility / Constant Density Conversions}~\label{IA}
As discussed earlier, incompressibility is a necessary assumption in previous concentrated electrolytes theories to extract the full cluster distribution functions~\cite{mceldrew2020theory,mceldrew2021correlated,mceldrew2021ion,McEldrewsalt2021,goodwin2022gelation,goodwin2023theory,markiewitz2024electric,markiewitz2025ionic,goodwin2025theory}. However, it is also useful for initial calculations when converting between molarity (M) and molality (m). Under incompressibility,
\begin{equation}
    \sum_i\varphi_i = 1
\end{equation}

\noindent where $\varphi_i = C_i^*v_i$ is the volume fraction of the $i^{th}$ species, $C_i^*$ is the effective number density, and $v_i$ is the volume of an individual molecule of species $i$. For simplicity, consider a Water-in-Salt Electrolyte, where $\varphi_++\varphi_-+\varphi_s=1$ and the volume of an individual water molecule is used as the reference site volume. Here from bulk electronuetrality, the volume fractions are also constrained as $\varphi_+/v_+=\varphi_-/v_-$. From the incompressibility constraint, rough calculations of the concentration and volume fractions are accessible from the molality ($m$) and the solvent-salt mole ratio ($r_s$). For a given molality,
\begin{equation}
    \varphi_+ = \left(1+\left(\frac{v_s}{mM_{s}}+v_-\right)\frac{1}{v_+}\right)^{-1}
\end{equation}

\noindent where $M_{s}$ is the molar mass of the solvent. For a given solvent-salt mole ratio, $r_s$,
\begin{equation}
    \varphi_+ = \frac{v_+}{v_sr_s+v_++v_-}
\end{equation}

Note that typically these theories  assert that the volume of each species stays constant with changing concentrations. While this approximation is rough as the density of the solution varies with concentrations, we will employ the approximation for our calculations reported here. This simplification is achieved by neglecting the variations that removes the need to calculate the effective volumes at a specific concentration, thereby, allowing an idealized volume to be used. Additionally, we can also convert between the molarity (M) and molality under the constant density approximation,
\begin{equation}
    m = \frac{v_s}{M_{s}}\left(\frac{10^{-3}}{N_A\text{M}}-v_+-v_-\right)^{-1}
\end{equation}

\noindent where $N_A$ is Avogadro's constant. One can also directly define other useful quantities, like the volume fraction of ions:
\begin{equation}
    \varphi_{ions} = \varphi_+\left(1+\frac{v_-}{v_+}\right) = 1-\varphi_s
\end{equation}

Of course, the incompressibility assumption is not necessary to use the MFAST or CEM theories presented here. Measuring the concentration in molarity directly allows for its application. Therefore, additional investigation could further improve the current theories. Note that as the CEM requires the volume fractions some mapping must be used to convert from the concentrations into the volume fraction of the system. However, the equilibrium distribution of the microstates from MFAST with the sticky cation case is independent of the application of the constant density approximation. Given that CEM is a function of the volume fractions, if the species volumes ($v_i$) do not scale proportionately to one another, then variations in the MFAST-CEM framework's predictions can be observed even when using the sticky cation approximation with $\Gamma_{+-}=\Gamma_{+s}$. In this case, one would need an explicit mapping of how the individual molecular volumes change with concentration. A case where this could occur is with larger polymer-like species where based on the solutions concentration and composition the species will take up more or less space depending on the solution.

\section{General Models in Cluster Effective Medium (CEM) Theory}
Here, we will cover a broad breadth of common effective medium theory models to highlight the robustness of the cluster effective medium (CEM) theory. This value can be seen through the models that utilize a similar physical picture, providing reasonable predictions. Similarly when we choose effective medium theory models that align with isolated transport environments, the predictions fail. This deviation is expected as the isolated transport environments do not align with existing physical understandings of these solutions. A compendium of common effective medium theory approaches is presented below for vehicular diffusion's contribution, whose specific applications and implications are discussed in the later sections.
\begin{equation}
    \label{SI_V_Diff}
    \bar{D}_{i|j}^{veh} = \begin{cases} 
       D_{i|j}^\circ & , \text{ Generic} \\
       D_{i|j}^\circ\varphi_s & , \text{ Wiener upper bound (UB) Simple} \\
      \left(\frac{\varphi_s}{D_{i|j}^\circ}+\frac{1-\varphi_s}{D_{i|j}^\bullet}\right)^{-1} & , \text{ Wiener lower bound (LB) Full} \\
       D_{i|j}^\circ\varphi_s + D_{i|j}^\bullet\left(1-\varphi_s\right) & , \text{ Wiener UB Full} \\
       D_{i|j}^\circ \varphi_s^{\alpha}& , \text{ Bruggeman Simple} \\
       D_{i|j}^\bullet+\left(D_{i|j}^\circ-D_{i|j}^\bullet\right)\left(\frac{\bar{D}_{i|j}^{veh}}{D_{i|j}^\circ}\right)^{1/d}\varphi_s& , \text{ Bruggeman Full} \\ D_{i|j}^\circ\frac{2\varphi_s}{3-\varphi_s} & , \text{ Hashin \& Shtrikman UB Simple} \\
       \left(\frac{\varphi_s}{D_{i|j}^\circ+2D_{i|j}^\bullet}+\frac{1-\varphi_s}{3D_{i|j}^\bullet}\right)^{-1}-2D_{i|j}^\bullet & , \text{ Hashin \& Shtrikman LB Full} \\
       \left(\frac{\varphi_s}{3D_{i|j}^\circ}+\frac{1-\varphi_s}{2D_{i|j}^\circ+D_{i|j}^\bullet}\right)^{-1}-2D_{i|j}^\circ & , \text{ Hashin \& Shtrikman UB Full} \\
       D_{i|j}^\circ\frac{3\varphi_s}{5-2\varphi_s} & , \text{ Maxwell-Garnett Needle Simple} \\
       \frac{3D_{i|j}^\circ\left(D_{i|j}^\bullet+D_{i|j}^\circ\right)+\left(1-\varphi_s\right)\left(D_{i|j}^\bullet-D_{i|j}^\circ\right)\left(D_{i|j}^\bullet+3D_{i|j}^\circ\right)}{3\left(D_{i|j}^\bullet+D_{i|j}^\circ\right)-2\left(1-\varphi_s\right)\left(D_{i|j}^\bullet-D_{i|j}^\circ\right)} & , \text{ Maxwell-Garnett Needle Full} \\
   \end{cases}
\end{equation} 

\noindent Here $\bar{D}_{i|j}^{veh}$ is the effective vehicular diffusivity of the $i^{th}$ species in its $j^{th}$ microstate, $D_{i|j}^\circ$ is the dilute vehicular diffusivity of the $i^{th}$ species in its $j^{th}$ microstate, $D_{i|j}^\bullet$ is the super-concentrated vehicular diffusivity of the $i^{th}$ species in the immobile region in its $j^{th}$ microstate, $\alpha$ is the shape factor of the inclusions, and $\varphi_s$ is the volume fraction of the solvent. For our purposes, we assume the effective diffusivity is axis independent, i.e. the diffusion coefficient for one principal axis is the same as the diffusion coefficient for the other principal axes. This assertion can be relaxed, for example, for an ellipsoid where it is defined on the various principal axes as,
\begin{equation}
    \label{alpha_g}
    \alpha_i^{-1} = 1-\frac{a_xa_ya_z}{8}\int_0^\infty \,\frac{dt}{\left(t+a_i\right)^2\sqrt{\left(t+a_x^2\right)\left(t+a_y^2\right)\left(t+a_z^2\right)}}
\end{equation}

\noindent where $a_i$ is the semiaxis of the ellipsoid along the $i^{th}$ principle direction~\cite{torquato2002random}. For simplicity, the inclusions can be treated as simple spheres unless otherwise specified, this means $\alpha$ = 3/2 \& d = 3. This simplification is also carried into the Hashin \& Shtrikman where different inclusion types will change the equation. Exploring the different shapes of these inclusions could refine the cluster effective medium approaches to account for deviations from these idealized inclusions.

The simple models neglect the mobile species moving through the immobile region, which is a reasonable approximation as these regions are associated clusters making them fairly impermeable to transport. The full models allow for transport through the immobile region and the diffusion in the immobile region is taken as the super-concentrated diffusivity measurement. The challenging nature of isolating these diffusion constants further motivates using the simple approaches as their parameters can be tied to specific experimental measurements. On the other hand, the hindered and hopping diffusivity constants can be roughly connected to experimental measurements. This connection is achieved by approximating the measured molecular diffusivity for a super-concentrated solution as solely hindered or structurally driven diffusion. This approximation is reasonable as the mobile species diffusivity in the mobile region is significantly reduced. However, a more exacting treatment would be to fit these hindered and hopping diffusivity constants using the MFAST-CEM framework with a specific effective medium theory approach. From this perspective, the measured dilute and super-concentrated diffusivity measurements can be used to solve for the hindered and/or hopping diffusivity constants. The trade-off with this more exacting treatment is that the values would be model-specific and require additional measurements to resolve both hindered and hopping diffusivity without overfitting. Moreover with MD simulations or advanced experimental methods, one potentially could explicitly determine the hindered diffusivity and hopping diffusivity as discussed in the main text. For the simplicity and robustness of our analysis, we approximate the measured diffusivity for a super-concentrated solution as the hindered or hopping diffusivity coefficient.

In the subsequent subsections, we examine how the mean-field associating site thermodynamics with cluster effective medium framework performs using the vehicular, hindered diffusivity, and vehicular with hopping models using Water-in-LiTFSI as the sample concentrated electrolyte. Furthermore, we observe that each consistent MFAST-CEM framework is still capable of quantitatively capturing the molecular diffusivity, ionic conductivity, viscosity, and dielectric permittivity profiles. Additionally, we see that the MFAST-CEM framework can capture qualitatively the cation transference number. Finally, we highlight how CEM theory is self-consistent since using non-physically grounded effective medium approaches lead to strong deviations from previous experimental measurements. 

\begin{table}
\caption{Ionic diffusivity parameterization for the mean-field associating site thermodynamics with cluster effective medium framework's predictions. These values were recorded at 25$^\circ$C except for the $\Delta g_{+}$ value, which was calculated from MD simulations at 26.85$^\circ$C.}
\label{tab:SI_Param_1}
\centering
\begin{tblr}{
  cell{1}{1-6} = {c},
  cell{2}{1-6} = {c},
  cell{2}{2} = {c=4}{},
  cell{3}{1-6} = {c},
  cell{4}{1-6} = {c},
  cell{5}{1-6} = {c},
  cell{3}{6} = {r=3}{},
  cell{6}{1-6} = {c},
  cell{6}{2} = {c=4}{},
  cell{7}{1-6} = {c},
  cell{8}{1-6} = {c},
  cell{9}{1-6} = {c},
  cell{7}{6} = {r=3}{},
  vline{2-8} = {1}{},
  vline{-} = {2-10}{},
  hline{1} = {2-7}{},
  hline{2-10} = {-}{},
}
    & $D_i^\circ$ (m$^2$/s) & $D_i^{\bullet}$ \& $D_i^{hop}$  (m$^2$/s) & $v_i$ (\AA$^3$) & $f_i$~\cite{mceldrew2021ion} & $\Delta g_{+}$ (kJ/mol)~\cite{mceldrew2021ion}\\
\textbf{Water-in-LiTFSI} &  &  &  &  &  6.46 \\
Li$^+$ & 9.8$\times10^{-10}$~\cite{li2019transport}  & 5.5$\times10^{-11}$~\cite{li2019transport} &  1.84 & 4 &  \\
TFSI$^-$ & 7.9$\times10^{-10}$~\cite{li2019transport} &  2.3$\times10^{-11}$~\cite{li2019transport} & 162.81~\cite{maglic2022molovol} & 3 &  \\
Water & 23.2$\times10^{-10}$~\cite{kim2021dynamic} & 11.0$\times10^{-11}$~\cite{kim2021dynamic} & 20.18~\cite{maglic2022molovol} & 1 & 
\end{tblr}
\end{table}

\begin{table}
\caption{Dielectric permittivity parameterization for the mean-field associating site thermodynamics with cluster effective medium framework's predictions. These values were recorded at 25$^\circ$C.}
\label{tab:SI_Param_2}
\centering
\begin{tblr}{
  cells = {c},
  vline{2-6} = {1}{},
  vline{-} = {2-3}{},
  hline{1} = {2-5}{},
  hline{2-4} = {-}{},
}
  & $\epsilon_r^\circ$ & $\epsilon_r^\bullet$ & $\epsilon_r^*$ & $\epsilon_r^\dagger$ \\
\textbf{Water-in-LiTFSI} & 78.61~\cite{kim2021dynamic} & 15.54~\cite{kim2021dynamic} & 52.52 & 5 
\end{tblr}
\end{table}

\newpage

\subsection{Hindered Diffusivity Approach}
Employing the hindered diffusivity approach allows for the mobile free species to diffuse through the immobile inclusions. Here, we show how this MFAST-CEM framework performs using the full Hashin \& Shtrikman bounds (HSU \& HSL), Bruggeman (Brug.), Wiener bounds (WU \& WL), and the Maxwell-Garnett needle (MGN) approaches. Employing the hindered diffusivity approach affects the effective diffusivity in a similar fashion to the hopping approach.

\begin{figure}[h!]
     \centering
     \includegraphics[width= .9\textwidth]{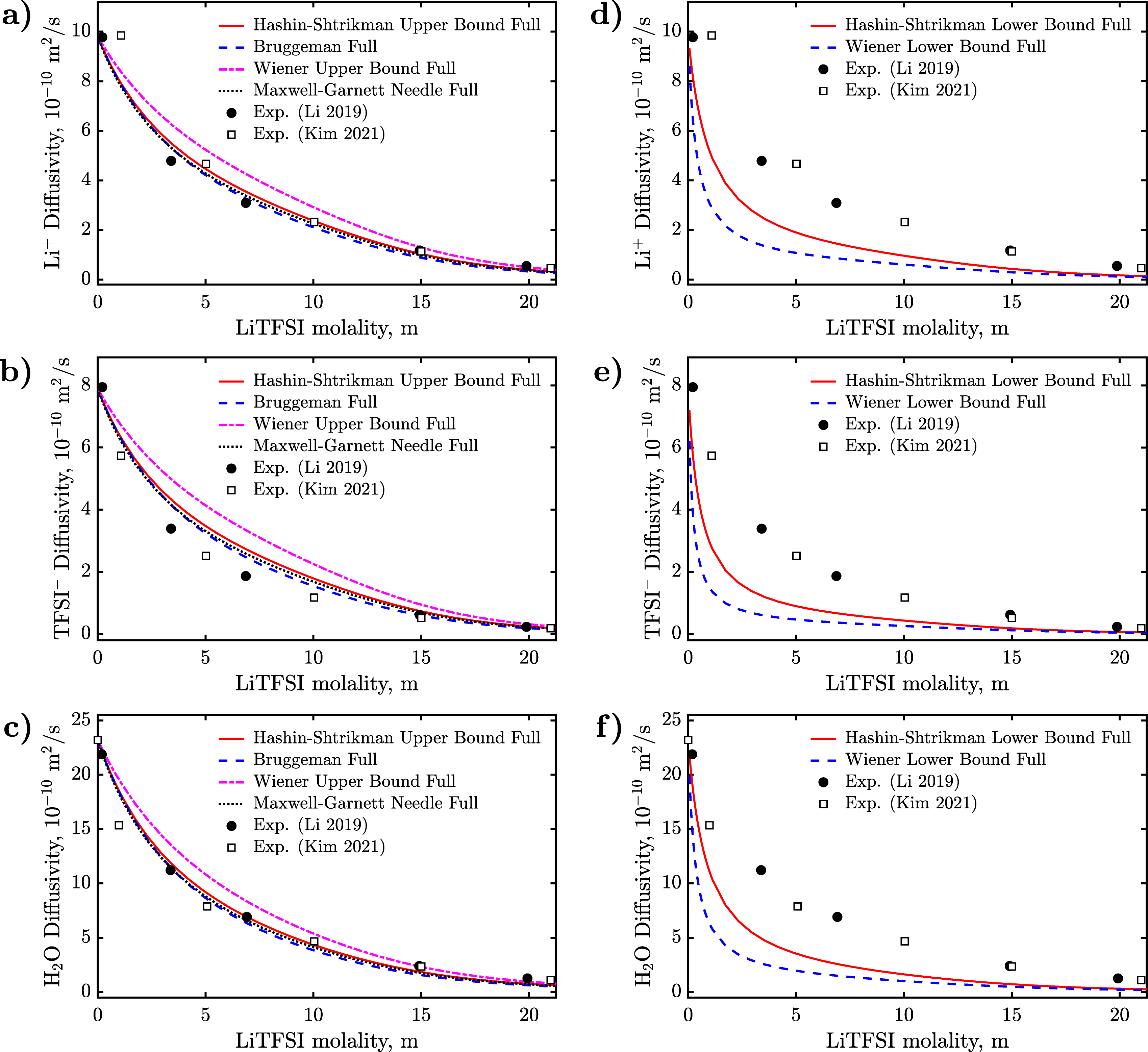}
    \caption{Molecular diffusivity of Water-in-LiTFSI using the hindered diffusivity approaches. Here we examine how the hindered effective medium approaches based on the MFAST-CEM framework with the Hashin \& Shtrikman bounds, Bruggeman, Wiener bounds, and Maxwell-Garnett needle formalisms perform against experimental data from the dilute to super-concentrated regimes~\cite{li2019transport,kim2021dynamic}. (a,d) Displays Li$^+$'s diffusivity. (b,e) Shows TFSI$^-$'s diffusivity. (c,f) Depicts H$_2$O's diffusivity. The framework is parameterized as shown in Table~\ref{tab:SI_Param_1} and modeled at 25$^\circ$C in line with the experimental measurements displayed here.}
     \label{fig:Hind_self_Diff}
\end{figure}

The MFAST-CEM framework's predictions for the diffusivity for Li$^+$ against experimental measurements are shown in Figure~\ref{fig:Hind_self_Diff}.a,d)~\cite{li2019transport,kim2021dynamic}. In Figure~\ref{fig:Hind_self_Diff}.a), the full HSU, Brug., WU, and MGN are able to quantitatively capture Li$^+$'s decaying diffusivity. We observe that the full Hashin \& Shtrikman and Wiener lower bounds are unable to qualitatively capture the decaying trend in Figure~\ref{fig:Hind_self_Diff}.d). The framework's predictions for the diffusivity for TFSI$^-$ compared against literature values are displayed in Figure~\ref{fig:Hind_self_Diff}.b,e)~\cite{li2019transport,kim2021dynamic}. Here, only the full HSU, Brug., and MGN approaches are able to quantitatively capture TFSI$^-$'s decaying diffusivity. In this case, the full Wiener upper bound is only able to qualitatively capture the observed decaying trend. The full Hashin \& Shtrikman and Wiener lower bounds are unable to qualitatively capture the observed trend in the TFSI$^-$'s diffusivity as shown in Figure~\ref{fig:Hind_self_Diff}.e). The framework's predictions for the diffusivity for H$_2$O against experimental measurements~\cite{li2019transport,kim2021dynamic} are shown in Figure~\ref{fig:Hind_self_Diff}.c,f). Once again, the full HSU, Brug., WU, and MGN approaches are able to quantitatively capture H$_2$O's decaying diffusivity as shown in Figure~\ref{fig:Hind_self_Diff}.c). In Figure~\ref{fig:Hind_self_Diff}.f), the full Hashin \& Shtrikman and Wiener lower bounds that are unable to qualitatively capture the observed trend in H$_2$O's diffusivity. Overall, the failure of the full HSL and WL approaches is expected as the assumption imposed to generate these bounds deviates from the underlying perspective expected in these concentrated electrolytes. The deviations seen in the full Wiener upper bound are expected, as it is the naive upper bound; and thus, it will sometimes overestimate these properties. This deviation also arises from the fact that the Wiener upper bound is the upper bound for anisotropic solutions and most electrolytes are viewed as isotropic meaning the Hashin \& Shtrikman is the more appropriate upper bound.

\newpage

\subsection{General Effective Medium Theory Predictions with Hopping}
\begin{figure}[h!]
     \centering
     \includegraphics[width= .45\textwidth]{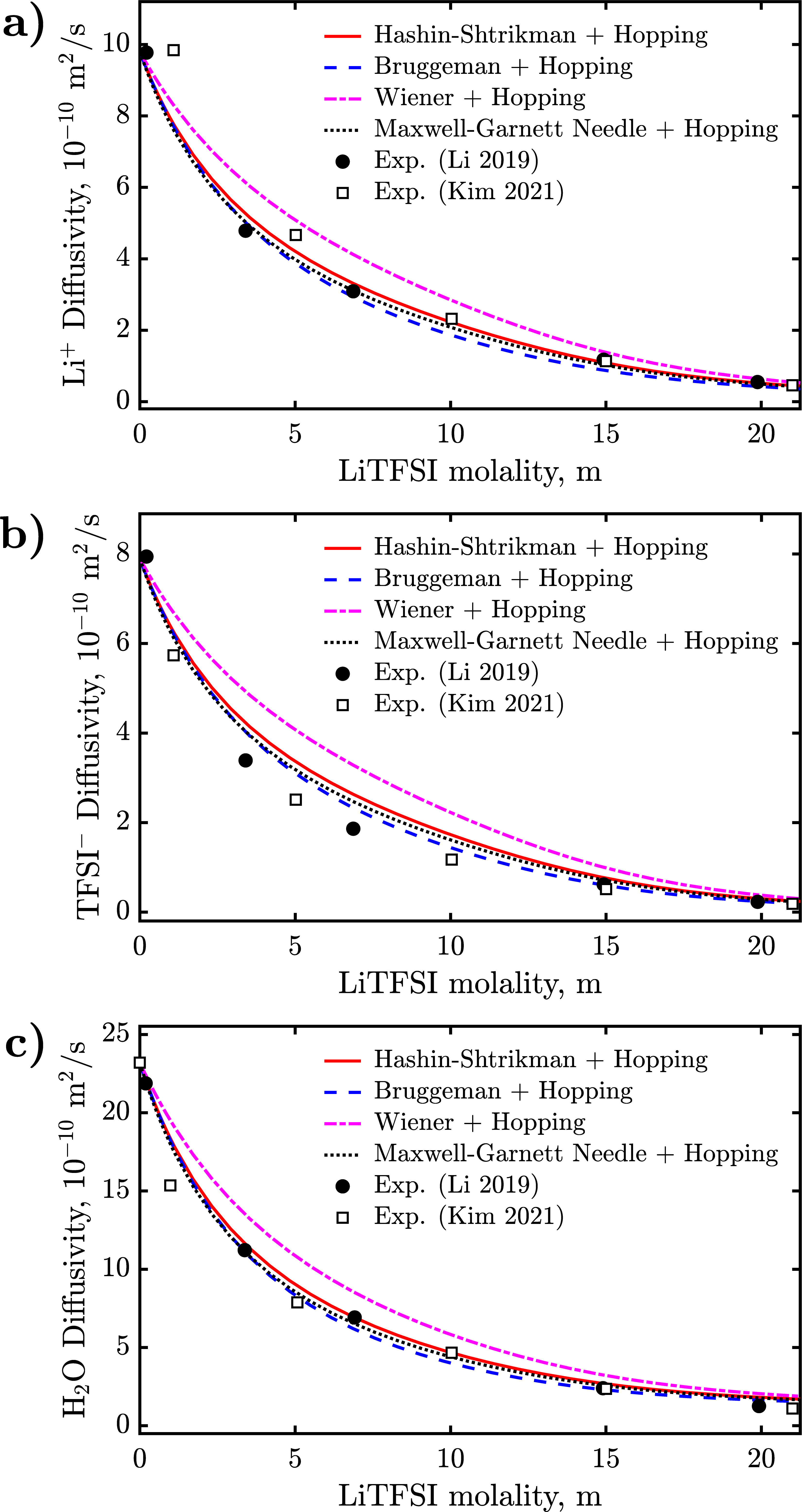}
    \caption{Molecular diffusivity of Water-in-LiTFSI using the vehicular with hopping diffusivity approaches. Here we examine how the vehicular with hopping diffusivity effective medium approaches based on the MFAST-CEM framework with the Hashin \& Shtrikman upper bound, Bruggeman, Wiener upper bound, and the Maxwell-Garnett needle formalisms perform against experimental data from the dilute to super-concentrated regimes~\cite{li2019transport,kim2021dynamic}. (a) Shows Li$^+$'s diffusivity. (b) Displays TFSI$^-$'s diffusivity. (c) Depicts H$_2$O's diffusivity. The framework is parameterized as shown in Table~\ref{tab:SI_Param_1} and modeled at 25$^\circ$C in line with the experimental measurements highlighted here.}
     \label{fig:Hopping_Diff}
\end{figure}

Incorporating hopping into the CEM perspective, the theory allows one to account for the different diffusivity transport modes, i.e. vehicular and structural. In the main text, only the Hashin \& Shtrikman upper bound (HSU) and Bruggeman (Brug.) based approaches are used for simplicity. Here, we show these implementations along with a few other approaches, such as the Wiener upper bound (WU) and Maxwell-Garnett needle (MGN) for the molecular diffusivity of Water-in-LiTFSI species in Figure~\ref{fig:Hopping_Diff}. In general, incorporating hopping could help explain the existence of the heavier diffusion tail. 

The MFAST-CEM framework's predictions for Li$^+$'s diffusivity profile compared against experimental measurements are shown in Figure~\ref{fig:Hopping_Diff}.a)~\cite{li2019transport,kim2021dynamic}. In this case, the HSU, Brug., WU, and MGN approaches with hopping are capable of quantitatively capturing the decaying Li$^+$ diffusivity profile. The framework's predictions for TFSI$^-$'s diffusivity profile against prior literature are displayed in Figure~\ref{fig:Hopping_Diff}.b)~\cite{li2019transport,kim2021dynamic}. Similar to the Li$^+$ diffusivity predictions, the HSU, Brug., and MGN approaches with hopping are capable of quantitatively capturing the decaying TFSI$^-$ diffusivity profile. The MFAST-CEM's predicted diffusivity profile for H$_2$O against experimental measurements are shown in Figure~\ref{fig:Hopping_Diff}.c)~\cite{li2019transport,kim2021dynamic}. Once again, the HSU, Brug., WU, and MGN approaches with hopping are capable of quantitatively capturing H$_2$O's decaying diffusivity profile. As with the hindered diffusivity, the approaches that align with the underlying physical structure of these concentrated electrolytes adequately capture the experimental data. The Wiener upper bound overestimate these macroscopic properties as it is the naive upper bound for anisotropic solutions.

\newpage

\subsection{Predictions without Hopping}
\begin{figure}[h!]
     \centering
     \includegraphics[width= .45\textwidth]{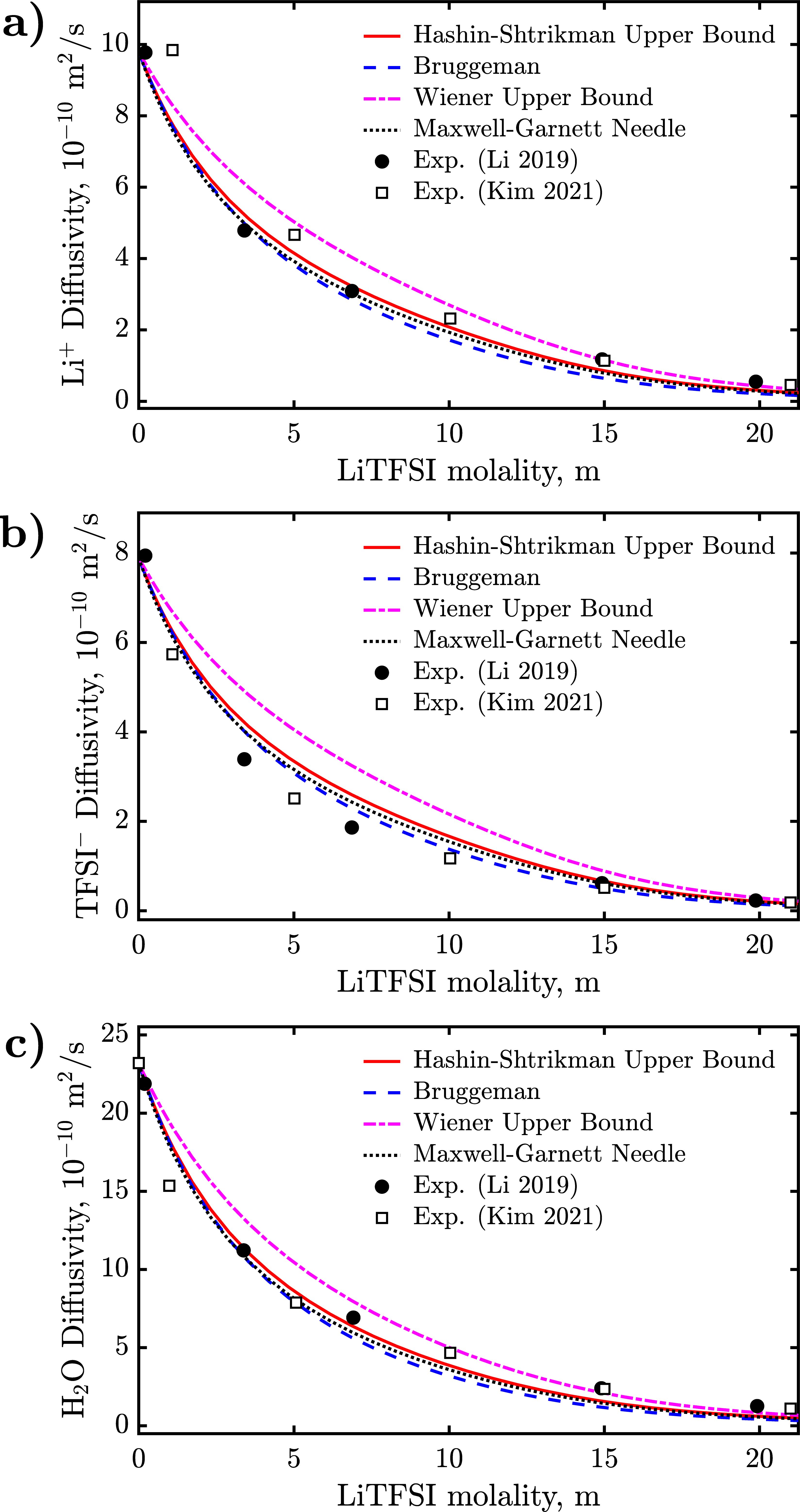}
      \caption{Molecular diffusivity of Water-in-LiTFSI using the vehicular diffusivity approaches. Here we examine how the vehicular diffusivity effective medium approaches based on the MFAST-CEM framework with the Hashin \& Shtrikman upper bound, Bruggeman, Wiener upper bound, and the Maxwell-Garnett needle formalisms perform against experimental data from the dilute to super-concentrated regimes~\cite{li2019transport,kim2021dynamic}. (a) Shows Li$^+$'s diffusivity. (b) Depicts TFSI$^-$'s diffusivity. (c) Displays H$_2$O's diffusivity. The framework is parameterized as shown in Table~\ref{tab:SI_Param_1} and modeled at 25$^\circ$C in line with the experimental measurements displayed here.}
     \label{fig:Simple_Diff}
\end{figure}

The previously discussed MFAST-CEM frameworks have been able to quantitatively capture the experimental data; however, these MFAST-CEM frameworks require an extra experiment to determine the concentrated diffusivity for both species. Conducting these molecular diffusivity measurements at high concentrations is experimentally more challenging than in the dilute regime. Of course, one could utilize molecular dynamics simulations to extract these parameters, but at increased computational costs. Therefore, using a simplified version of the CEM theory without hopping could avoid additional experiments or simulations. This simplification removes part of the heavy tail that the hopping is implemented to capture, but with the trade-off of quicker implementation and less parameterization. Here, we will consider the Hashin \& Shtrikman upper bound (HSU), Bruggeman (Brug.), Wiener upper bound (WU), and Maxwell-Garnett needle (MGN) approaches with only the solvent mobile region as shown in Figure~\ref{fig:Simple_Diff}.

The MFAST-CEM framework's predictions for the diffusivity of Li$^+$ compared against existing experimental measurements are displayed in Figure~\ref{fig:Simple_Diff}.a)~\cite{li2019transport,kim2021dynamic}. Similar to the previous approaches, the HSU, Brug., WU, and MGN methods are capable of quantitatively capturing the decaying Li$^+$ diffusivity profile. The CEM's predictions for TFSI$^-$'s diffusivity against experimental measurements are shown in Figure~\ref{fig:Simple_Diff}.b)~\cite{li2019transport,kim2021dynamic}. Once again, the HSU, Brug., and MGN approaches quantitatively capture the decaying TFSI$^-$ diffusivity profile. However, here we see that the Wiener upper bound approach is only able to qualitatively capture the observed trend as it overpredicts TFSI$^-$'s diffusivity profile when compared to reported experimental measurements. In Figure~\ref{fig:Simple_Diff}.c), the MFAST-CEM framework's predictions for H$_2$O's diffusivity profile against experimental data are reported~\cite{li2019transport,kim2021dynamic}. In this case, the HSU, Brug., WU, and MGN methods quantitatively capture the decaying H$_2$O diffusivity profile. Notably using only the Gibbs free energy of cation association ($\Delta g_+$) and the dilute diffusivities ($D_i^\circ$), the simple vehicular framework parameterized with independent simulations and experiments is capable of quantitatively capturing the molecular diffusivity profiles. Therefore, using the simple MFAST-CEM framework is reasonable for initial property predictions; however, it may underaccount for the diffusivity in the more concentrated regimes where structural diffusion can become non-negligible.
 
Considering all of the MFAST-CEM framework's predictions for the molecular diffusivity in Water-in-LiTFSI a consistent trend in the adequate approaches is present. The Hashin \& Shtrikman upper bound, Bruggeman, and Maxwell-Garnett needle can quantitatively capture the molecular diffusivity independent of the subtype of CEM theory used. Furthermore, the Wiener upper bound can quantitatively capture the trends but can also deviate from experimental measurements leading to its predictions becoming qualitative at times. The Wiener upper bound deviations are consistent with the inconsistent molecular structuring enforced, since it uses an anisotropic upper bound for an isotropic solution. Moreover, the Wiener and Hashin \& Shtrikman lower bounds fail to even qualitatively capture the molecular diffusivity measurements. Once again, this failure is consistent with selecting a model with molecular structuring that is inconsistent with the physical solution.

These findings are self-consistent with the construction of the Cluster Effective Medium formalism, since CEM theory is formulated on top of effective medium theory. Therefore, the applied CEM theories are constrained by their original formulations. For example, the lower bounds were designed around isolated highly diffusive regions; hence, their physical perspective differs from the actual percolating solvent environment observed in previous studies of Water-in-LiTFSI~\cite{borodin2017liquid}. As a result of the underlying physics differing from that of the lower bounds formulation, CEM theories designed around them should be expected and do fail to capture the profiles. Moreover while the Wiener bounds are designed for anisotropic solutions, these solutions are considered isotropic; therefore, the Wiener upper bound sometimes coincidentally quantitatively captures these diffusivity profiles given it is the naive upper bound for these properties. The Bruggeman and Maxwell-Garnett needle approaches are founded on a random distribution of these regions that is aligned with existing understanding of these concentrated electrolytes. The Maxwell-Garnett needle model exists between the Hashin \& Shtrikman upper bound and Bruggeman approaches producing reasonable predictions; but, additional investigation would be required to conclude that the inclusions have a needle-like shape. Overall, these findings highlight the robustness of CEM theory's ability to predict the molecular diffusivity in these concentrated electrolytes and self-consistently explain why certain effective medium theory approaches will fail to quantitatively or even qualitatively capture the experimental data. 

\subsection{Predictions from Capturing the Diffusivity}

While understanding and predicting the ionic diffusivity is critical for electrolyte design, there exist important properties that depend on the diffusivity such as the cation transference number. In this section, we examine how the implementation of various MFAST-CEM frameworks perform at predicting these macroscopic properties. 

\subsubsection{Cation Transference Number}

Experimentally determining the transference number can be complex, given the different methods and definitions. For this reason when comparing the framework's predictions, we are looking more towards the qualitative trends. Additionally, we compare the predictions against two independent experimental data sets~\cite{li2019transport,kim2021dynamic}. To determine the cation transference number ($t_+$), we assert the simplest definition,
\begin{equation}
    \label{SI_trans}
    t_+=\frac{\mathcal{D}^{eff}_+}{\mathcal{D}^{eff}_++\mathcal{D}^{eff}_-}
\end{equation}

\begin{figure}[h!]
     \centering
     \includegraphics[width= 1\textwidth]{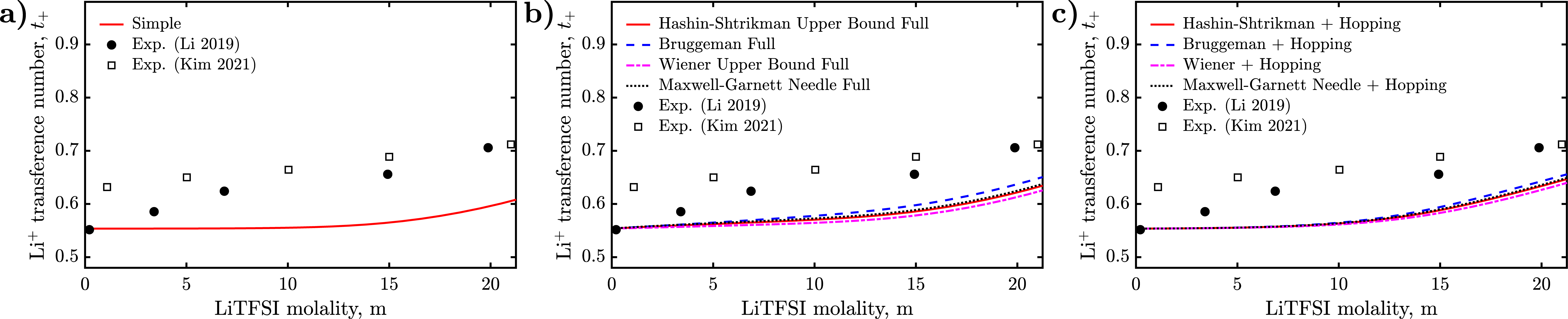}
     \caption{Cation transference number of Water-in-LiTFSI using a variety of MFAST-CEM framework based approaches. (a) Demonstrates the framework's prediction without hopping, here they all collapse to the same prediction. (b) Shows the framework's prediction with hindered diffusivity using various reasonable effective medium theory approaches. (c) Displays the framework's prediction with hopping using various effective medium theory approaches. The framework is parameterized as shown in Table~\ref{tab:SI_Param_1} and modeled at 25$^\circ$C in line with the experimental measurements displayed here~\cite{li2019transport,kim2021dynamic}.}
     \label{fig:Cat_trans}
\end{figure}

The MFAST-CEM framework's predictions for the Li$^+$ transference number are displayed for the simple vehicular, the hindered diffusivity, and the hopping approaches against experimental measurements as shown in Figure~\ref{fig:Cat_trans}~\cite{li2019transport,kim2021dynamic}. In the simple vehicular approach, the effective diffusivity scale is $D_{i|j}^\circ f(\varphi_s)$, as shown in Eqn.~\eqref{SI_V_Diff}, thus the predicted $t_+$ will collapse to a single curve. The vehicular predictions are shown in Figure~\ref{fig:Cat_trans}.a), where we observe an increasing $t_+$ with molality. Here, the vehicular MFAST-CEM predictions grow at a slower rate than the experimental measurements~\cite{li2019transport,kim2021dynamic}. In both experimental data sets, an increasing trend in $t_+$ with molality is observed. In Li \textit{et al}.'s measurements, a quick rise occurs before apparently slowing down around concentrated values between 7 m and 15 m before increasing again through the super-concentrated regime~\cite{li2019transport}. In Kim \textit{et al.}'s measurements, they record a notably higher initial cation transference number at 1 m and observe a gradual increase in $t_+$ from the dilute regime to the super-concentrated regime~\cite{kim2021dynamic}. 

In Figure~\ref{fig:Cat_trans}.b), we examine how the hindered MFAST-CEM predictions fare in capturing the Li$^+$ transference number. Here, we consider how the full Hashin \& Shtrikman upper bound (HSU), Bruggeman (Brug.), Wiener upper bound (WU), and the Maxwell-Garnett needle (MGN) approaches perform in predicting the trends in $t_+$ with molality. In all these approaches, the MFAST-CEM predictions capture the qualitative increasing trend of $t_+$ with molality. 

Here, we investigated how the hopping MFAST-CEM approaches perform in capturing how the Li$^+$ transference number varies with molality as displayed in Figure~\ref{fig:Cat_trans}.c). In this set of models, we will be examining the capabilities of the HSU, Brug., WU, and MGN approaches with hopping to produce the trends in $t_+$ with molality. In this case, all the approaches display trends of increasing $t_+$ with molality, suggesting they are qualitatively able to capture the experimental data. 

Overall, we observe that the MFAST-CEM framework approaches consistent with the expected environments can adequately capture the qualitative trends in the Li$^+$ transference number, as seen in Figure~\ref{fig:Cat_trans}. Obtaining quantitative predictions for $t_+$ is more challenging as the myriad of experimental procedures used to determine the transference number leads to variations in the reported values.

\subsection{Dielectric Permittivity}
\begin{figure}[h!]
     \centering
     \includegraphics[width= .95\textwidth]{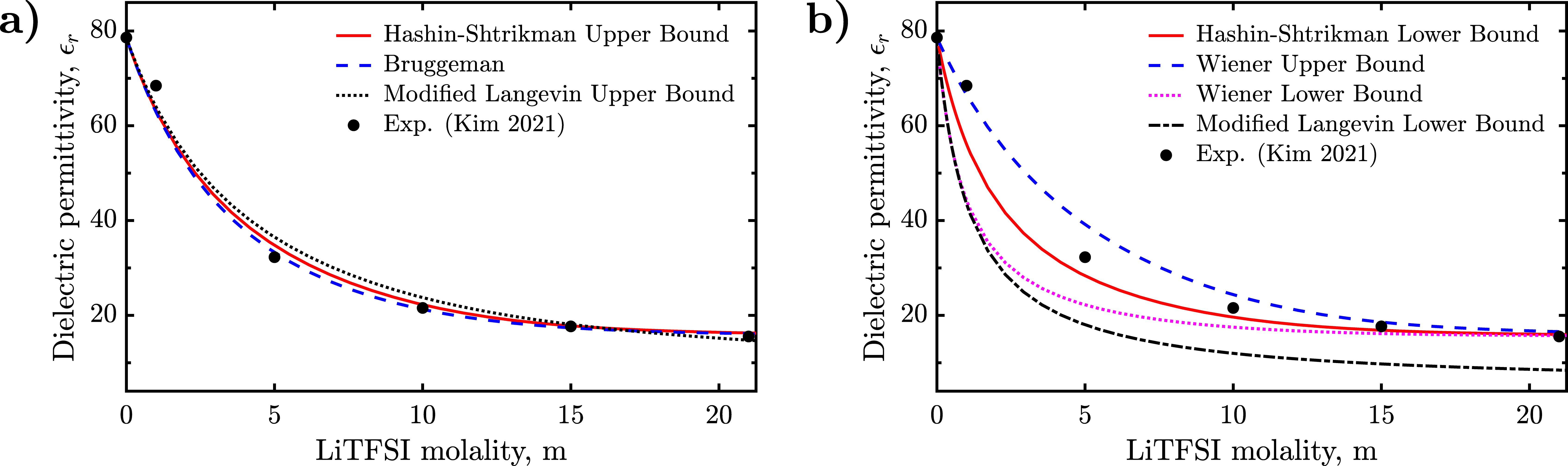}
     \caption{Dielectric permittivity for Water-in-LiTFSI from the MFAST-CEM framework. (a) Shows the framework's prediction for the CEM based approaches aligned with the physical structure expected: Hashin \& Shtrikman upper bound, Bruggeman, and modified Langevin upper bound approaches. (b) Displays the framework's predictions for CEM based approaches that are misaligned with the underlying physical structure expected: Hashin \& Shtrikman lower bound, Wiener upper bound, Wiener lower bound, and modified Langevin lower bound approaches. The framework is parameterized as shown in Table~\ref{tab:SI_Param_1} and Table~\ref{tab:SI_Param_2}. Furthermore, the framework is applied at 25$^\circ$C to align with the experimental measurements displayed here~\cite{kim2021dynamic}.}
     \label{SI_fig:DIE}
\end{figure}

The dielectric permittivity of a solution reflects how well the medium is able to polarize in response to an electric field. Similar to the molecular diffusivity, dielectric permittivity is considered to be a quantity classically accessible with effective medium theory. Therefore, the MFAST-CEM framework is expected to be capable of providing keen insights into how the dielectric permittivity in these concentrated electrolyte solutions varies with changes in the molality. Furthermore, we would expect the CEM models that employ a underlying structure consistent with those expected in the electrolytes to provide quantitatively accurate predictions; whereas those models that fail to align should deviate significantly. Here, we will compare our various MFAST-CEM framework approaches to predict the dielectric permittivity with molality for Water-in-LiTFSI against previous experimental measurements as shown in Figure~\ref{SI_fig:DIE}. For the parameterization, see Table~\ref{tab:SI_Param_2}. For the exact formulation, see Eqn.~\eqref{SI_V_Diff} where the $\varphi_s$ would be replaced with $\phi_{s|free}$ and the diffusion constants would be replaced with the analogous dielectric permittivity parameters. For the modified Langevin approaches, they are explained in full in the main text.

We explore the MFAST-CEM framework's formulations that align with the physical structure expected and observed in the WiSEs, namely the Hashin \& Shtrikman upper bound, Bruggeman, and modified Langevin upper bound cases in Figure~\ref{SI_fig:DIE}.a). In all these cases, the framework's predictions begin around $\epsilon_r\sim 80$ before gradually decaying to around $\epsilon_r\sim 15$. These predictions are in quantitative agreement with previous experimental measurements~\cite{kim2021dynamic}. Now, consider the MFAST-CEM framework's formulations that utilize models that should not align with the underlying physical structuring, namely the Hashin \& Shtrikman lower bound (HSL), Wiener bounds (WU \& WL), and modified Langevin lower bound (MLL) shown in Figure~\ref{SI_fig:DIE}.b). In this case, the HSL, WL, and MLL approaches predicted that the dielectric permittivity decays rapidly at the start, leading to them deviating from the experimental measurements~\cite{kim2021dynamic}. However, the WU approach that is inconsistent with the isotropic nature of these electrolytes appears to quantitatively capture the experimental data. Note the accuracy with the Wiener upper bound appears to be coincidental as when used for the molecular diffusivity is does not show similar accuracy compared to the Hashin \& Shtrikman upper bound. Overall this result further highlights the robustness of CEM theory when using the proper underlying approach and its fidelity. Employing a CEM model that agrees with the physical structure leads to reasonable predictions of the experimental measurements. Conversely, using a model that is inconsistent with the underlying structure typically leads to deviations from the experimental measurements; however their application can be coincidentally accurate. This accuracy is merely mathematical as it comes from the numerical gap being small between the different structures' functional expressions for certain “pure phase” parameters.

\subsubsection{Modified Langevin Approach}
In order to derive the modified Langevin approach, a few simplifications were employed to avoid introducing additional parameterization. From this derivation one can also arrive at a modified version of the Langevin correction for the free and associated solvents, 
\begin{equation}
    \label{Langevin_free_bound}
     \epsilon_r^{eff} = 1 + c_{s|free}\frac{p_s^2}{3\epsilon_0k_BT} + c_{s|assoc}\frac{2p_s^2}{9\epsilon_0k_BT}.
\end{equation}
    
However as we are using a cluster effective medium approach and not a local approach, we consider only the ratios of the individual molecules' contributions to back out the correction factor for the modified Langevin approach. Previously the dielectric permittivity profile for Water-in-Salt Electrolytes was explored by McEldrew \textit{et al.}, where they calculated the concentrated dielectric permittivity and dipole moment for Water-in-LiTFSI and Water-in-LiOTf~\cite{mceldrew2018theory}. These values were obtained by a linear regression of dielectric permittivity from MD simulations as a function of the concentration of free water, using the long wavelength limit of their theory as the function. Here, they found $\epsilon_{LiTFSI}^\bullet=10.1$ and $\epsilon_{LiOTf}^\bullet=8.2$; however, in this case the dielectric permittivity contribution of the associated water is not distinguished from the ions' contribution. Other refined Langevin style corrections based on a local approach have been explored and show promising results by accounting for the local electric field and other effects~\cite{gavish2016dependence}.

\section{Applying Cluster Effective Medium (CEM) Theory}
In order to apply Cluster Effective Medium (CEM) to predict macroscopic properties, one needs to understand the underlying physics and structures in these concentrated solutions. Understanding the physics of the macroscopic property of interest enables one to identify the potential modalities individual microstates can influence. The identification of vehicular and structural transport modes and the influence of the degree of association on the cluster's ability to undergo said transport mode persist as a critical motif. Similarly, capturing the underlying structure of the concentrated electrolytes is essential. An important part of CEM theory is its ability to leverage continuum perspectives of composites to the molecular-level. However to do this successfully, proper characterization of the solution is needed, which could include whether highly conductive domains are fully connected or isolated. These distinctions are embedded into traditional effective medium theories to derive upper and lower bound estimates for these macroscopic properties. Finally, there is the model parameterization that is done with selected molecular dynamic simulations and experimental measurements, which enables the MFAST-CEM framework to predict the macroscopic properties' variations with concentration and potentially temperature.

\subsection{Model Parameterization}
In order to parameterize the MFAST-CEM framework, one needs the Gibbs free energy of cation association ($\Delta g_+$). This parameter is traditionally obtained through molecular dynamics (MD) simulations~\cite{mceldrew2021correlated,mceldrew2021ion}. Additionally this parameter should be temperature dependent, but for our analysis this effect should be negligible. This temperature dependence is currently minimized as we only considered measurements at temperatures similar to those of  the MD simulations from which $\Delta g_+$ was extracted. Even when neglecting the intrinsic variations in the Gibbs free energy of cation association, one can still account for the Arrhenius temperature dependency to initially account for the variations. For the molecular sizes and functionalities, these can be obtained from experiments as well as simulations. Finally, obtaining the physical constants like the dilute diffusivity can be explicitly measured experimentally or with simulations. However, the concentrated diffusivity is a more sophisticated value to determine. While using a super-concentrated diffusivity measurement here allows for the parameterization to be model-independent, this treatment is not fundamentally rigorous. To make the protocol more rigorous, employing experimental techniques or MD simulations to identify the vehicular and structural contributions individually would be the best practice. Here, there is a trade-off between exactness and utility, as leading-order characterization and property prediction using the protocol shown allows for robust analysis without sophisticated additional characterization. 

\subsection{Guidance on model selection and application}
Overall, both the simple vehicular, hindered, and hopping based approaches with our mean-field associating site thermodynamics with cluster effective medium (MFAST-CEM) framework perform reasonably well at quantitatively capturing macroscopic properties in these concentrated electrolytes. Therefore, selecting which one to use should be determined with respect to the application. For reducing experimental costs and still reasonably capturing the quantitative trends, the simple vehicular CEM approaches should be used. If the highly concentrated regime is of interest and more refined quantitative predictions are sought, then the hopping or hindered based CEM approaches should be considered. Above all else when utilizing these approaches, one should ensure that the physical perspective imposed aligns with the underlying assertions present in the effective medium theory element. This suggestion is supported by the robust exploration of CEM approaches used where we showed that the ones that failed to align with the physical perspective tended to perform significantly worse than the ones that aligned with the expected physical environments. Beyond simple accuracy, choosing a CEM theory that works but fails to align with underlying physics is more aligned with curve fitting may hinder application to other systems, and might fail to provide greater physical intuition for designing electrolytes.

\section{Mean-Field Associating Site Thermodynamics (MFAST) Theory Predictions}

The mean-field associating site thermodynamics (MFAST) theory is able on its own to provide keen insights into the local structuring and microscopic distributions of species in these concentrated electrolytes. In the supplemental information of the companion paper~\cite{Compan_PRL}, some of its predictions and their variations with molality for Water-in-LiTFSI are shown such as the association probabilities, equilibrium distribution of microstates, and volume fractions. Displayed here is the how small temperature variations effect the predicted association probabilities in MFAST. For these predictions, we will be using the parameters shown in Table~\ref{tab:SI_Param_1}.

\subsection{Association Probability Temperature Dependence}
\begin{figure}[h!]
     \centering
     \includegraphics[width= .95\textwidth]{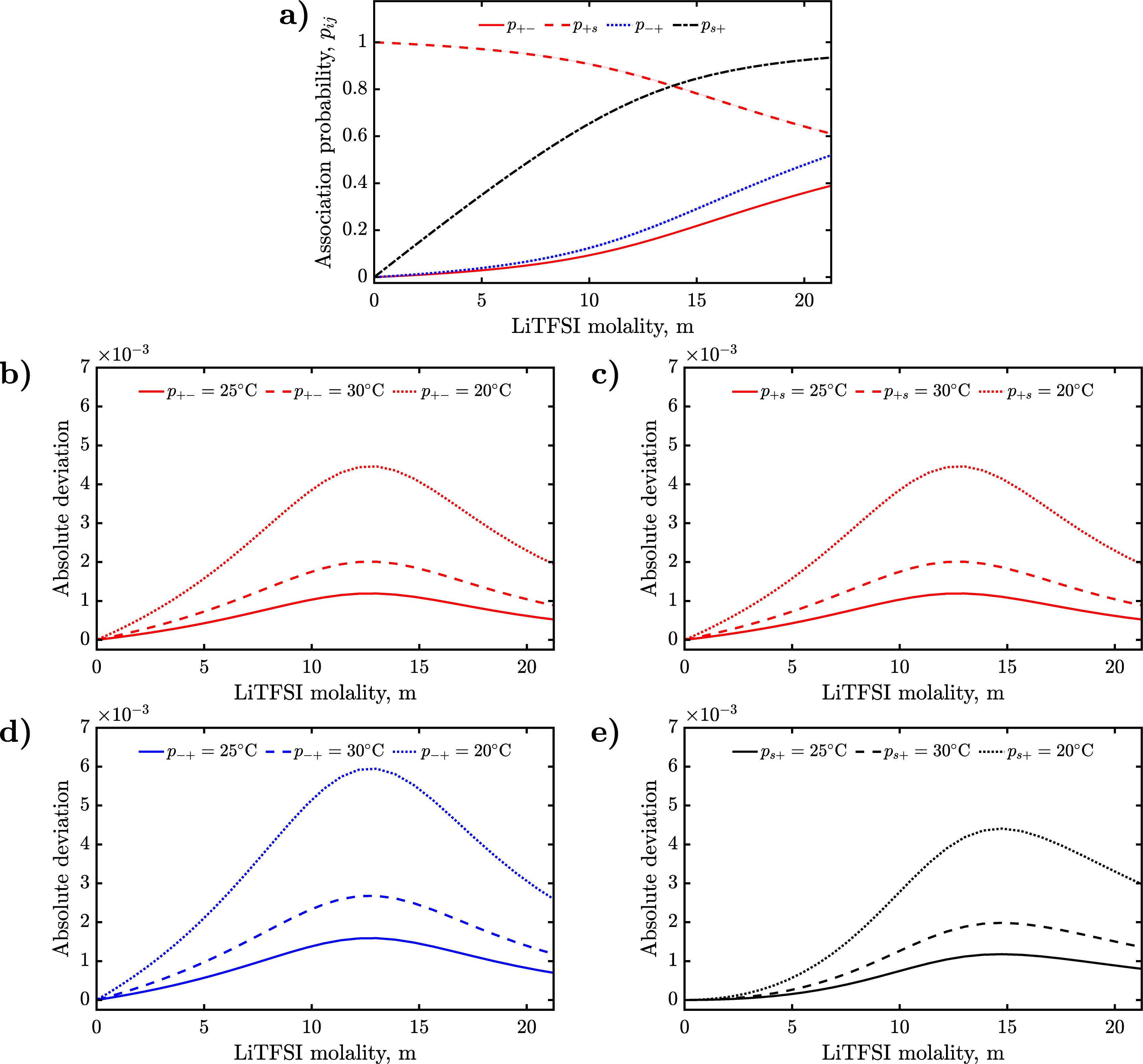}
     \caption{Association probabilities temperature dependence with constant Gibbs free energy of cation association for Water-in-LiTFSI. (a) Shows how little the association probabilities deviate from their values taken at 26.85$^\circ$C with varying molality~\cite{mceldrew2021ion}. (b) Displays the absolute deviations in $p_{+-}$'s values predicted from the 26.85$^\circ$C measurement with varying molality against the values at 25$^\circ$C, 30$^\circ$C, and 20$^\circ$C. (c) Depicts the absolute deviations in $p_{+s}$'s values calculated from the 26.85$^\circ$C simulations with varying molality against the values at 25$^\circ$C, 30$^\circ$C, and 20$^\circ$C. (d) Visualizes the absolute deviations in $p_{-+}$'s values predicted from the 26.85$^\circ$C measurement with varying molality against the values at 25$^\circ$C, 30$^\circ$C, and 20$^\circ$C. (e) Shows the absolute deviations in $p_{s+}$'s values predicted from the 26.85$^\circ$C measurement with varying molality against the values at 25$^\circ$C, 30$^\circ$C, and 20$^\circ$C. The MFAST theory is parameterized as shown in Table~\ref{tab:SI_Param_1}.}
     \label{fig:DG_Temp_Prob}
\end{figure}

Here, we will consider the impact of temperature variations on the predicted association probabilities from the mean-field associating site thermodynamics (MFAST) theory. If the intrinsic temperature dependence of the Gibbs free energy of cation association ($\Delta g_+$) is neglected, these variations will only appear in the exponential of the equilibrium constant. Given that $\Delta g_+$ was obtained from molecular dynamics (MD) simulations conducted at 300K, we will examine how small variations in temperature will influence the association probabilities shown in Figure~\ref{fig:DG_Temp_Prob}. Overall, small changes in the temperature do not create significant deviations in the association probability. In Figure~\ref{fig:DG_Temp_Prob}.a), these deviations are nearly invisible. Zooming into the absolute deviations in Figure~\ref{fig:DG_Temp_Prob}.b-e), one can see these deviations are less than 0.01 from the values predicted at 300K corresponding to the temperature of the MD simulations used to extract the $\Delta g_+$. Beware, this result does not mean $\Delta g_+$ can be treated as a constant. Temperature dependent MD simulations should be conducted to explore its intrinsic temperature dependence, which could significantly vary the predictions from MFAST. Also the variations in temperature here are relatively small meaning larger changes in temperature still can modify these association probabilities and in turn the broader predictions.

\newpage

\bibliography{Theory.bib}

\end{document}